\documentclass[aps,prb,reprint,superscriptaddress,nofootinbib]{revtex4-2}
\usepackage{amsmath,amssymb,amsfonts,mathtools,bm,graphicx,booktabs}
\usepackage[dvipsnames]{xcolor}
\usepackage{hyperref}
\hypersetup{breaklinks=true,colorlinks=true,linkcolor=blue,citecolor=blue,urlcolor=blue}

\definecolor{ink}{RGB}{24,70,113}

\begin{document}
\title{Stability from symmetry breaking in critical spin liquids}
\author{Yunchao Zhang} 
\affiliation{Department of Physics, Cornell University, Ithaca, New York 14853, USA}

\begin{abstract}
We exhibit how breaking a microscopic lattice symmetry can stabilize a critical quantum spin liquid in the infrared. 
The mechanism arises because symmetry breaking can shift how the residual microscopic symmetries act on the infrared degrees of freedom. 
In a honeycomb lattice Dirac spin liquid, we demonstrate that breaking lattice rotation can lead to a spatial background coupling to the spatial component of the topological current and continuously unpins monopole crystal momenta without moving the Dirac nodes, 
allowing translations to forbid a previously permitted relevant perturbation. 
This leads to a family of symmetry embeddings consistent with 't Hooft anomaly matching.
At generic incommensurate momenta, translations forbid all flux-changing perturbations, enforcing an exact emergent $U(1)_{\mathrm{top}}$ monopole charge symmetry in the infrared. 
We illustrate an obstruction to this mechanism in the conventional square lattice staggered-flux Dirac spin liquid.
Our results establish a route to protecting critical quantum matter through continuously tuning microscopic symmetry.
\end{abstract}
\maketitle

\section{Introduction}
While conformal field theories (CFTs) commonly arise at continuous quantum phase transitions, including those beyond the conventional Landau paradigm \cite{senthil_sci_2004,senthil_prb_2004}, a more intriguing possibility is that they describe stable phases of matter, in which criticality persists over a finite region of the microscopic phase diagram without fine-tuning \cite{hermele_prb_2004,hermele_prb_2005,*hermele_prberr_2007,zou_prx_2021}. 
On the theoretical front, a natural question is whether one can develop an intrinsic characterization of the emergence and stability of these states, without relying on a particular microscopic construction.
Recent developments have highlighted the importance of 't~Hooft anomalies \cite{thooft_nato_1980} in addressing this question \cite{wang_prx_2017,zou_prx_2021}. In particular, the generalized Lieb-Schultz-Mattis-Oshikawa-Hastings (LSMOH) constraints \cite{lieb_ann_1961,oshikawa_prl_2000,hastings_prb_2004} of a microscopic system can be formulated in terms of anomalies that must be matched by the emergent low-energy theory \cite{cheng_prx_2016,cho_prb_2017,jian_prb_2018,ye_scipost_2022,zou_arxiv_2026}. Central to this approach is the embedding of the ultraviolet (UV) microscopic symmetries into the symmetries of the infrared (IR) CFT, which informs both the compatibility of a CFT with a microscopic system and its stability against symmetry-allowed perturbations.

Frustrated quantum magnets provide a natural setting to explore these questions through the emergence of quantum spin liquids \cite{anderson_mrr_1973,balents_nat_2010,broholm_sci_2020,savary_rpp_2016,zhou_rmp_2017}.
An important class of such states in two spatial dimensions is the $U(1)$ Dirac spin liquid (DSL) \cite{affleck_prb_1988,hastings_prb_2000,hermele_prb_2004,hermele_prb_2005,ran_prl_2007,hermele_prb_2008}, described at low energies by $N_f$ massless Dirac fermions coupled to an emergent \(U(1)\) gauge field (QED\(_3\)).
In the absence of monopole perturbations, QED\(_3\) flows to an interacting CFT for a sufficiently large number of fermion flavors \cite{appelquist_prl_1988,karthik_prd_2016,karthik_prd2_2016,karthik_prd_2019,albayrak_prd_2022}.
A growing body of numerical work has provided evidence for DSL physics in relatively simple spin Hamiltonians, notably on the kagome \cite{ran_prl_2007,hermele_prb_2008,he_prx_2017,hu_prl_2026} and triangular \cite{iqbal_prb_2016,hu_prl_2019,wietek_2024_prx} lattices, although the precise nature of the ground states in these systems remains under debate \cite{yan_sci_2011,depenbrock_prl_2012,jiang_prl_2026}. 
Experimentally, studies of several frustrated quantum magnets have reported thermodynamic and spectroscopic signatures consistent with the presence of Dirac spinons \cite{bordelon_nat_2019,lee_prb_2019,ding_prb_2019,bag_prl_2024,zeng_nat_2024,ma_prb_2024,wu_prl_2025}.
Additionally, the DSL provides a natural theoretical playground in which one can establish a robust UV-IR correspondence and comprehensively understand anomalies and nonperturbative dynamics \cite{zou_prx_2021,calvera_arxiv_2021,ye_scipost_2022,zhang_scipost_2025,zhang_scipost_2026}.

Although lattice symmetries can protect the Dirac fermions from acquiring a mass \cite{wen_prb_2002}, the compact gauge field gives rise to local monopole operators that change the total gauge flux \cite{polyakov_nucl_1977,borokhov_jhep_2002,borokhov_jhep_2002b}.
The monopoles are relevant in the renormalization group sense at the QED$_3$ fixed point, as shown by large-$N_f$ \cite{dyer_arxiv_2013} and numerical calculations \cite{karthik_prd_2019,karthik_prd_2024}. Thus, whether the critical DSL can be realized as a stable phase depends crucially on whether these monopole operators are allowed as perturbations by the UV symmetries.
Recently, considerable progress has been made in understanding the microscopic symmetry quantum numbers of monopole operators in DSLs \cite{alicea_prb_2008,song_nat_2019,song_prx_2020,zhang_scipost_2025,zhang_scipost_2026,zhang_arxiv_2026}. 
In particular, the conventional \(N_f=4\) DSLs on the square and honeycomb lattices possess a symmetry-allowed fundamental monopole and are therefore expected to be unstable.

One would ordinarily expect that breaking a microscopic symmetry can only destabilize a critical state, since additional relevant perturbations may become symmetry allowed. 
Here, we study a different possibility: a deformation changes embedding of the remaining symmetries into the IR CFT, causing a previously allowed relevant perturbation to be symmetry forbidden.
We show how this mechanism can arise in the context of the $N_f=4$ $U(1)$ DSL on the honeycomb lattice by using a continuously tunable topological response to realize a stable DSL phase. 
Building on the relationship between monopole momentum and polarization \cite{song_prr_2021},
we examine how breaking threefold rotation allows a previously symmetry-trivial monopole to acquire continuously tunable crystal momentum, thereby enabling the remaining translations to forbid its proliferation. 
This can be understood from analyzing the topological current operators of the IR global symmetry.
We also identify an obstruction to this mechanism in the conventional square-lattice staggered-flux state.
The possibility that rotation symmetry breaking could unpin monopole
momenta was noted in Ref.~\cite{song_nat_2019}; we 
formulate its more general realization in terms of anomaly matching and cohomology classes of deformed symmetry embeddings.
We conclude with a discussion on numerical and experimental signatures of this symmetry breaking induced stability.

\section{Symmetry embeddings and monopole momenta}
\label{sec:sym_embedding}

\subsection{Stability through deformable symmetry embeddings}
\label{sec:embedding}

\begin{figure*}[!htbp]
\centering
\includegraphics[width=1\textwidth]{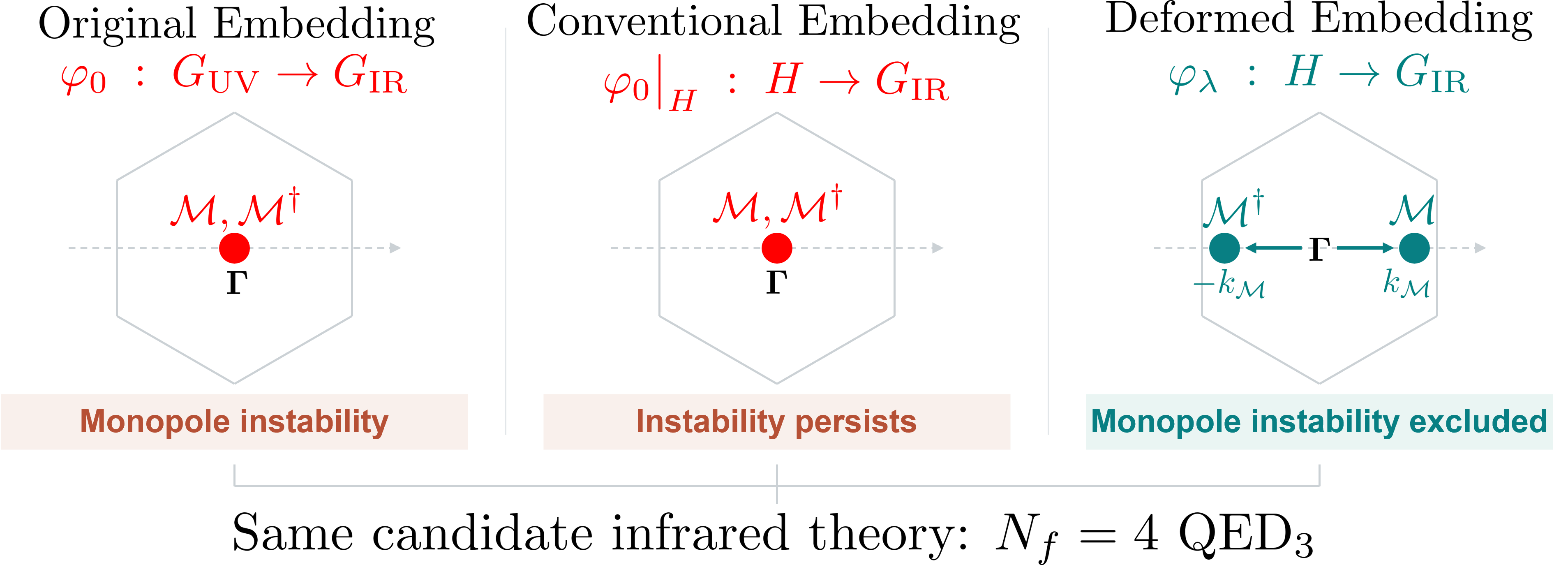}
\caption{Illustration of how varying the symmetry embedding changes the symmetry-allowed perturbations of a fixed CFT and its stability.
In the above, an originally unstable DSL (left panel) due to a translation-invariant monopole $\mathcal{M}$, through a symmetry breaking perturbation $\lambda$, can continue to be unstable as is the conventional expectation (center panel), or can be stabilized through the monopoles acquiring crystal momenta (right panel).}
\label{fig:embedding}
\end{figure*}
The realization of an IR CFT must include its emergent symmetry actions under the UV symmetries such as the lattice space group.
Denoting the microscopic UV symmetry group by $G_{\mathrm{UV}}$ and the emergent IR symmetry group by $G_{\mathrm{IR}}$, the symmetry action in the IR is specified by a homomorphism
\begin{equation}
    \varphi: G_{\mathrm{UV}} \longrightarrow G_{\mathrm{IR}},
    \label{eq:map}
\end{equation}
which we refer to as the symmetry embedding
\cite{zou_prx_2021,ye_scipost_2022}.

Here, $G_{\mathrm{IR}}$ includes both internal and spacetime symmetries.
For example, a lattice translation displaces the lattice coordinates by one lattice vector, but it may act as an internal flavor rotation on the low-energy fields under $\varphi$. 

To test compatibility under anomaly matching, let $\mathcal A_{\mathrm{UV}}$ denote the LSMOH anomaly of the microscopic spins and $\mathcal A_{\mathrm{IR}}$ the 't~Hooft anomaly of the CFT. The anomaly matching condition states
\begin{equation}
    \varphi^*\mathcal A_{\mathrm{IR}}=\mathcal A_{\mathrm{UV}},
    \label{eq:anomaly-match}
\end{equation}
so the IR anomaly pulled back under $\varphi$ must reproduce the UV anomaly of the lattice system \cite{zou_prx_2021,ye_scipost_2022,zou_arxiv_2026}.
Eq.~\eqref{eq:anomaly-match} is a necessary condition for this infrared realization to be consistent.\footnote{In special cases, it may not be a sufficient condition, as shown in recent work \cite{li_arxiv_2026}.}

We now consider a deformation of strength $\lambda$ that explicitly breaks $G_{\mathrm{UV}}$ to a subgroup $H$.
Let $\varphi_0$ denote the embedding before the deformation and $\iota:H\hookrightarrow G_{\mathrm{UV}}$ the subgroup inclusion. The simplest case is that $H$ continues to act through the restricted embedding $\varphi_0\circ\iota$. In that case, every perturbation invariant under $G_{\mathrm{UV}}$ remains invariant under $H$: lowering the symmetry cannot forbid an operator in the IR that was previously allowed.\footnote{The common expectation is that there will only be more symmetry-allowed operators in the IR. If the additional perturbations are irrelevant, the system stays in the basin of attraction of the original CFT. 
If the perturbations are relevant, however, the flow may reach a different fixed point (such as in the $O(N)$ model with cubic anisotropy \cite{carmona_prb_2000,hasenbusch_prb_2023}) or leave criticality altogether.} 
Anomaly matching, however, requires only that the embedding $\varphi_\lambda:H\to G_{\mathrm{IR}}$ satisfy the weaker condition,
\begin{equation}
    \varphi_\lambda^*\mathcal A_{\mathrm{IR}}
    =\iota^*\mathcal A_{\mathrm{UV}}
    =(\varphi_0\circ\iota)^*\mathcal A_{\mathrm{IR}},
    \label{eq:restricted-anomaly}
\end{equation}
assuming the same IR CFT is to describe the $\lambda$-deformed UV system.
It is only the \emph{anomalies} that must agree, so the two embeddings need not act identically on the operators of the CFT. 
We will see in Section~\ref{sec:lsm-anomaly} that the symmetry embeddings along $\lambda$ for the DSL are connected by a continuous path of homomorphisms, so their induced maps on classifying spaces are homotopic and their anomaly pullbacks agree.
As we highlight, changing the symmetry embedding can remove a previously allowed, relevant $\varphi(G_{\mathrm{UV}})$ singlet perturbation without changing the underlying IR CFT, leading to a previously fine-tuned CFT being a stable phase in the IR.
We illustrate this for the DSL schematically in Figure~\ref{fig:embedding}.

\subsection{Flavor and flux symmetries of the Dirac spin liquid}
\label{sec:qed3-monopoles}
To apply the symmetry embedding of Eq.~\eqref{eq:map} to the DSL, we first identify its global symmetry $G_{\mathrm{IR}}$.
In both lattice constructions we will consider, the spinons have two Dirac valleys and carry physical spin $1/2$,
leading to $N_f=4$ QED$_3$ in the IR,
\begin{equation}
    \mathcal L_{\mathrm{DSL}}
    = \sum_{\alpha=1}^{4}
      \bar\psi_\alpha\gamma^\mu(\partial_\mu-i a_\mu)\psi_\alpha
      +\frac{1}{4e^2}f_{\mu\nu}f_{\mu\nu},
    \label{eq:qed3-lagrangian}
\end{equation}
where $f_{\mu\nu}=\partial_\mu a_\nu-\partial_\nu a_\mu$ is the field strength of the emergent gauge field $a_{\mu}$.
At the putative IR conformal fixed point, the four fermions can be rotated into one another by an emergent $SU(4)$ flavor symmetry \cite{hermele_prb_2004,hermele_prb_2005}. 

The gauge $U(1)$ symmetry also gives rise to a dual global $U(1)_{\mathrm{top}}$ \cite{borokhov_jhep_2002,borokhov_jhep_2002b} symmetry, with current
\begin{equation}
    j^\mu_{\mathrm{top}}
    =\frac{1}{2\pi}\epsilon^{\mu\nu\rho}\partial_\nu a_\rho,
    \quad
    q_{\mathrm{top}}=\frac{1}{2\pi}\int_{\Sigma}f_{12}.
    \label{eq:flux-current}
\end{equation}
The conservation of this current follows from the Bianchi identity and by Dirac quantization \cite{dirac_1931}, $q_{\mathrm{top}}\in\mathbb{Z}$. 
We will denote monopole operators that carry $q_{\mathrm{top}}$ charge by $\mathcal{M}_q$ and $\mathcal{M}$ as the fundamental monopole with $q_{\mathrm{top}}=1$.
In the path integral, $\mathcal{M}$ can be thought of a point insertion of $2\pi$ gauge flux. While this operator is local, $\mathcal{M}$ cannot be expressed a polynomial of the matter or gauge fields.
Instead, it is a disorder operator defined by prescribing a singular behavior of the gauge field
near the insertion point.

In the presence of matter, the bare fundamental monopole operator carries a $U(1)$ gauge charge of $-N_f/2$ and must be dressed by the fermionic matter fields.
For $\mathcal{M}$, this involves occupying two of the four fermion zero modes, each of which are Lorentz scalars but carry the same flavor numbers as the original Dirac fermion.
This can be understood intuitively in
the
large $N_f$ limit, in which fluctuations of the gauge field are
suppressed and the bare monopole operator 
creates
a uniform $2\pi$ flux. The properties of zero modes
can then be deduced from a theory of free Dirac fermions
in a constant background magnetic flux; by the Atiyah-Singer index theorem, each Dirac cone contributes a single zero-energy mode in this flux background.

For the case of $N_f=4$, there are $\binom{4}{2}=6$ fundamental monopole operators transforming as $\wedge^2\bm4=\bm 6$ under the $SU(4)$ flavor symmetry, or equivalently, a fundamental vector under $SU(4)/\mathbb{Z}_2\simeq SO(6)$.
We see that the faithful global symmetry of the DSL is
\begin{equation}
    G_{\mathrm{IR}}=\frac{SU(4)\times U(1)_{\mathrm{top}}}{\mathbb{Z}_4}=\frac{SO(6)\times U(1)_{\mathrm{top}}}{\mathbb{Z}_2},
    \label{eq:g_ir_faithful}
\end{equation}
where $\mathbb{Z}_4$ identifies the center of $SU(4)$ with a $\pi$ rotation in $U(1)_{\mathrm{top}}$.
Under $SU(2)_{\mathrm{spin}}\times SU(2)_{\mathrm{valley}}$, the six fundamental monopoles decompose as
\begin{equation}
    \bm 6_{SO(6)}
    =(\bm 3,\bm 1)\oplus(\bm 1,\bm 3).
    \label{eq:six}
\end{equation}
We denote the spin triplet by $\bm S$ and the three spin singlets by $\bm{V}=\{V_+,V_0,V_-\}$.
In the form of a real $SO(6)$ vector, we have
\begin{equation}
\bm6_{SO(6)}=
\left(
\bm S,\;
iV_0,\;
\frac{V_++V_-}{\sqrt2},\;
\frac{V_+-V_-}{i\sqrt2}
\right).    
\end{equation}
The two same-valley singlets occupy opposite spins in a single valley, while $V_0$ occupies one zero mode in each valley.
For a spin-rotation invariant spin liquid, only a fugacity for $\bm V$ may be allowed in the low-energy action. 

For any given $G_{\mathrm{UV}}$ symmetry, the projective symmetry group \cite{wen_prb_2002} projected to the Dirac spinons specifies the embedding of 
\begin{equation}
    G_{\mathrm{UV}}\rightarrow SO(6)\subset G_{\mathrm{IR}},
\end{equation}
in addition to operations such as time reversal and reflection that may reverse $U(1)_{\mathrm{top}}$ charge.
The remaining $U(1)_{\mathrm{top}}$ action, originating from the occupied spinon sea, must be specified either from nonperturbative arguments \cite{song_prx_2020,calvera_arxiv_2021,zhang_arxiv_2026} or numerically calculating correlations of the fermionic spinons hopping in a flux background \cite{song_nat_2019,song_prr_2021}.

\subsection{Continuous deformations of topological symmetry embeddings}
\label{sec:current-perturbations}

How can a lattice deformation affect the symmetry quantum numbers of the monopoles?
Most straightforwardly, the deformation can displace the Dirac nodes, which changes the momenta of the fermion mode dressing.
However, a more general picture from the continuum field theory comes from analyzing the two sets of conserved currents of the DSL \cite{ye_scipost_2022}.
The fifteen currents of $SO(6)$ are the flavor
currents of the Dirac fermions, whereas the single current of
$U(1)_{\mathrm{top}}= SO(2)_{\rm top}$ measures gauge flux:
\begin{equation}
    j_A^\mu=\bar\psi\gamma^\mu T^A\psi,
    \qquad
    j_{\rm top}^\mu
    =\frac{1}{2\pi}\epsilon^{\mu\nu\rho}\partial_\nu a_\rho .
    \label{eq:dsl-currents}
\end{equation}
Here, $T^A$ are the fifteen traceless Hermitian generators of $SU(4)$
acting on the spin and valley indices. Although both sets of currents
have a protected scaling dimension two, a uniform coupling to a current can have
dramatic effects on the IR CFT. 
We expect the temporal currents to drive the system away from the QED$_3$ fixed point.\footnote{A chemical potential for $j_A^0$ dopes the Dirac fermions, leading to a finite Fermi surface. For example, a Zeeman field lowers
the energy of the spin-up cone relative to the spin-down cone and can
produce particle and hole pockets even at zero net gauge charge.
A chemical potential for $j_{\rm top}^0=f_{xy}/(2\pi)$ instead favors
a nonzero density of emergent magnetic flux.
The spinons then see an
orbital magnetic field rather than a shift of their chemical potentials;
in a uniform flux background their spectrum forms Landau levels.
For both of these temporal currents, we expect the IR to realize a different theory than the QED$_3$ fixed point.}

A spatial flavor current, by contrast, generally moves the Dirac nodes in momentum space. For a
constant source along one flavor generator $T$, the spatial Dirac
operator contains $-i\partial_i-A_iT$. A flavor with eigenvalue $t$
therefore sees $k_i-tA_i$: its Dirac nodes move.\footnote{
Other more complicated combinations of $T$ can be relevant and lead to behavior such as gapping the nodes.}
In contrast, the spatial components of the $U(1)_{\rm top}$ current are
$j_{\rm top}^x=-f_{\tau y}/(2\pi)$ and
$j_{\rm top}^y=f_{\tau x}/(2\pi)$. 
Consequently, a source for the spatial
flux current couples to the transverse emergent electric field.
To probe the theory, we introduce
a static background $b_\mu=(0,\bm b)$ for the $U(1)_{\mathrm{top}}$ symmetry. 
From Eq.~\eqref{eq:qed3-lagrangian}, the deformed
Lagrangian is
\begin{align}
    \mathcal L[\bm b]
    &=\mathcal L_{\rm DSL}+i b_i j_{\rm top}^i
    \label{eq:spatial-flux-source}
\end{align}
As it is only a background field for the global $U(1)_{\mathrm{top}}$ symmetry,
$\bm b$ does not enter the covariant derivative of a
spinon.

At first sight, a constant $\bm b$ appears to do nothing, as the added
term is a total derivative.
While this observation is correct for smooth
configurations with no boundary contribution,
in the
presence of monopole
insertions $\mathcal M_{q_j}(X_j)$, the Bianchi identity
reads
\begin{equation}
    \partial_\mu j_{\rm top}^\mu(X)
    =\sum_j q_j\,\delta^{(3)}(X-X_j).
    \label{eq:bianchi}
\end{equation}
which can be seen by integrating the left-hand side over a small neighborhood of
$X_j$.
Writing $b_\mu=\partial_\mu\chi$ with
$\chi(X)=\bm b\cdot\bm r$, we integrate the source term by parts to obtain the action
\begin{align}
    S[\bm b]-S[0]
    &=i\int d^3X\,(\partial_\mu\chi)j_{\rm top}^\mu \nonumber\\
    &=-i\sum_j q_j\,\bm b\cdot\bm r_j.
    \label{eq:flux-source-insertions}
\end{align}
For a monopole--antimonopole pair, we have
\begin{equation}
    \langle\mathcal M_q(\tau,\bm r)\mathcal M_q^\dagger(0,0)\rangle_{\bm b}
    =e^{iq\bm b\cdot\bm r}
     \langle\mathcal M_q(\tau,\bm r)\mathcal M_q^\dagger(0,0)\rangle_0 ,
    \label{eq:ward}
\end{equation}
so a charge-$q$ field that
contributed to a lattice correlation at momentum $\bm k_0$ now
contributes at $\bm k_0+q\bm b$, modulo a reciprocal lattice vector.
All six fundamental monopoles experience the same shift.
The anti-monopoles
shift oppositely, and flux-neutral fermion bilinears do not shift at
all.

The field theory argument we have developed determines the momentum shift per unit flux, but
not the value of $\bm b$ produced by a specific microscopic deformation. The
latter is supplied by the polarization response.
Explicitly, a change in
the gauge-charge polarization per unit cell with lattice vectors $\bm a_{1,2}$ imparts $\bm k_{\mathcal{M}}$ monopole momentum,
\begin{equation}
    \delta\bm k_{\mathcal{M}}=\left(\bm b\cdot\bm a_1,\,\bm b\cdot\bm a_2\right)
    =2\pi\left(-\delta P_2,\,\delta P_1\right)
    \pmod{2\pi}.
    \label{eq:polarization-twist}
\end{equation}
An important implication of this discussion is that, simply examining the IR Dirac dispersion alone is insufficient to determine whether a microscopic deformation changes the symmetry embedding or destabilizes the DSL.
The spatial topological-current coupling provides a mechanism by which this expectation can fail, as a deformation can leave the local conformal data unchanged while modifying the action of microscopic translations on flux-changing operators. We demonstrate this explicitly on the honeycomb lattice model below.

\section{Stability from symmetry breaking on the honeycomb lattice}
\label{sec:honey}

\subsection{Parton construction and microscopic symmetries}
\label{sec:honey-model}
\begin{figure}[!tb]
\centering
\includegraphics[width=0.4\textwidth]{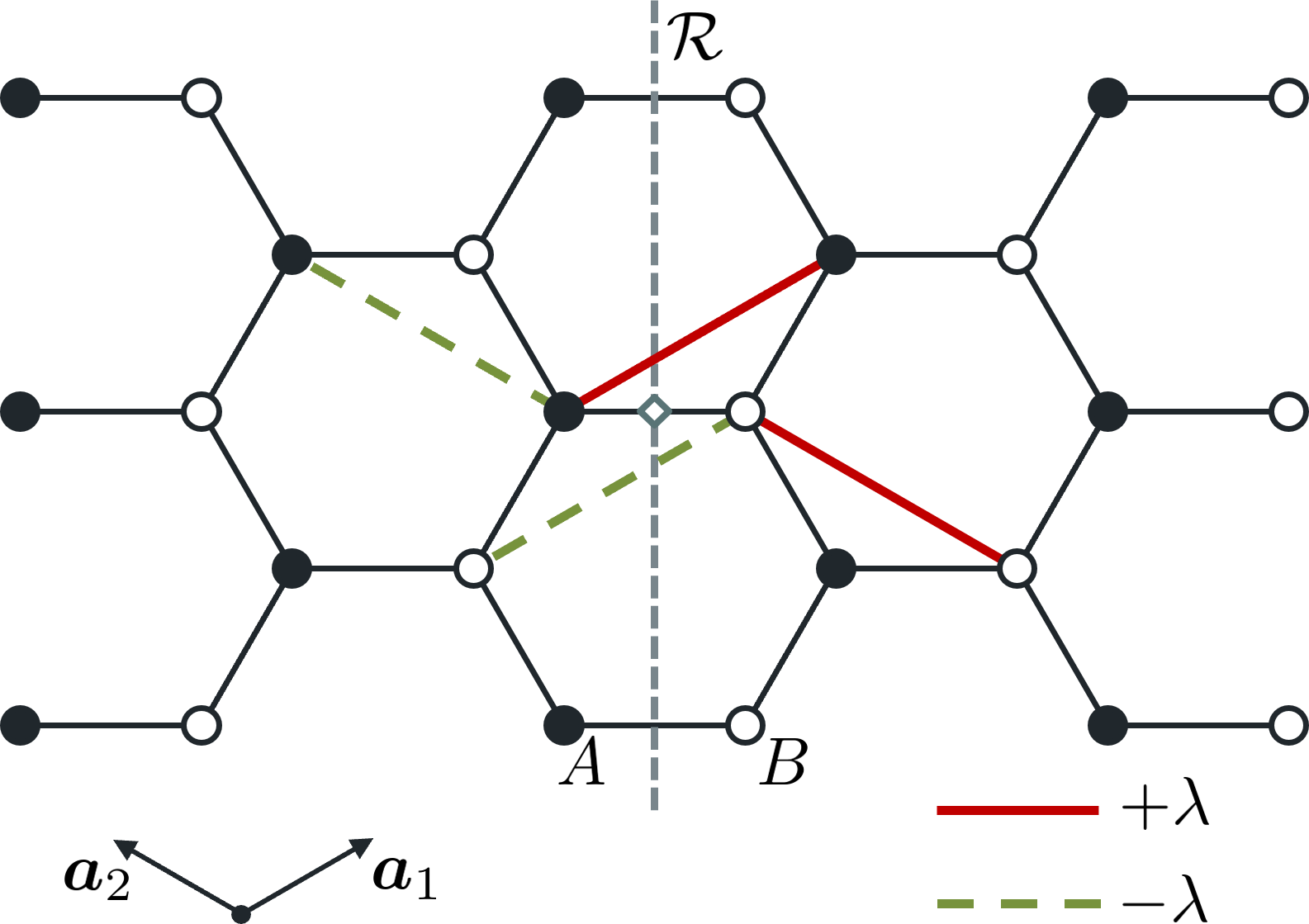}
\vspace{0.1em}
\includegraphics[width=0.5\textwidth]{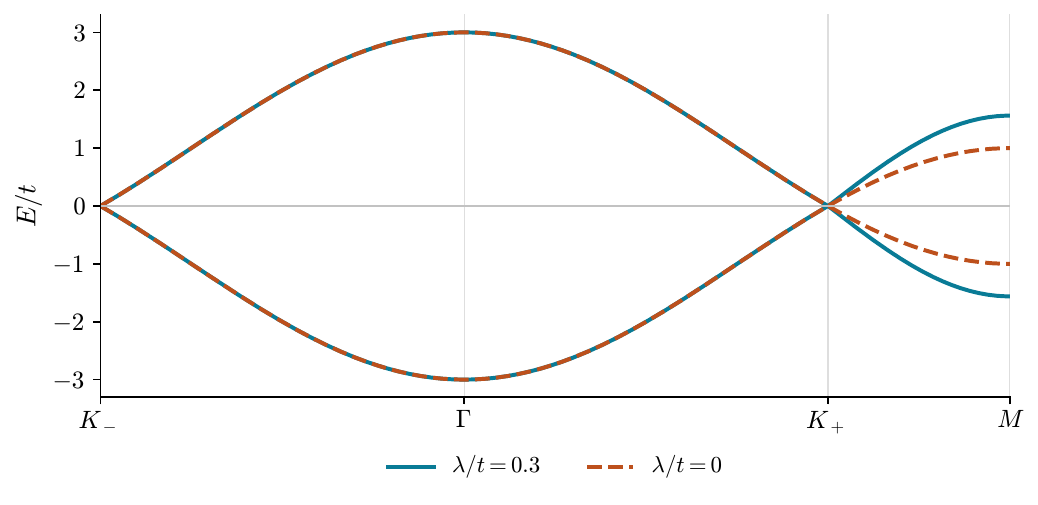}
\caption{Lattice deforming hopping patterns defining the honeycomb lattice Dirac spin liquid and spinon dispersion.}
\label{fig:models}
\end{figure}
We begin with the DSL on the honeycomb
lattice, which arises from a single
uniform, real, bipartite hopping. Our aim is to break the
threefold rotation through a deformation of the honeycomb lattice while preserving translations, spin rotations, and
time reversal.
We represent a spin $1/2$ on site $i$ by fractionalizing the spin operator into
fermionic spinons $f_i=(f_{i\uparrow},f_{i\downarrow})^T$, with
\begin{equation}
    \bm S_i=\frac12 f_i^\dagger\bm\sigma f_i,
    \qquad f_i^\dagger f_i=1 .
\end{equation}
The site constraint generates the emergent $U(1)$ gauge symmetry, acting as $f_i\rightarrow e^{i\alpha_i}f_i$.
Let $\bm a_1$ and $\bm a_2$ be primitive vectors of equal length at
$120^\circ$, and label the two sites in cell
$\bm r=r_1\bm a_1+r_2\bm a_2$ by $A$ and $B$. We place the unit cell
origin at the midpoint of the $A$--$B$ bond. With spin indices
suppressed, consider the hopping ansatz (see Figure~\ref{fig:models})
\begin{align}
    H_h={}&t\sum_{\bm r} f_{\bm r A}^\dagger
    \bigl(f_{\bm r B}+f_{\bm r-\bm a_1,B}
                       +f_{\bm r+\bm a_2,B}\bigr)
    \nonumber\\
    &+\lambda\sum_{\bm r,u}\eta_u f_{\bm r u}^\dagger
    \bigl(f_{\bm r+\bm a_1,u}-f_{\bm r+\bm a_2,u}\bigr)
    +\mathrm{h.c.},
    \label{eq:hh}
\end{align}
where $t>0$, $\lambda$ is real, and $\eta_{A,B}=\pm1$.
On sublattice $A$, the second-neighbor amplitudes in the three bond
directions are $\lambda,-\lambda,0$; on $B$, their signs are reversed.
A threefold rotation is therefore no longer a symmetry. 
Eq.~\eqref{eq:hh} hosts Dirac nodes at $\bm K_\pm=\pm(2\pi/3,2\pi/3)$ in coordinates notated by 
\begin{equation}
    k_i=\bm k\cdot\bm a_i.
\end{equation}
We remark that strictly speaking, the $\lambda=0$ point has an emergent $SU(2)$ gauge symmetry due to a particle-hole symmetry \cite{wen_prb_2002,song_prx_2020};
to separate the choice of gauge group from the breaking of lattice rotation, we should view the above as a $U(1)$ descendant obtained by adding a weak, real same-sublattice hopping of amplitude $\epsilon$. An explicit choice, which preserves all the physical symmetries, is given in Appendix~\ref{app:psg} and vanishes to cubic order at both Dirac points. 
At fixed $\epsilon\ne0$, turning on $\lambda$ breaks the threefold rotation within an already $U(1)$ ansatz. 
Therefore, our results hold in the limit of infinitesimal $\epsilon$.\footnote{The exact mechanism of monopole momentum unpinning and DSL stabilization is robust and holds at finite $\epsilon$.} The point $\epsilon=\lambda=0$ itself is the $SU(2)$ parent.

The microscopic symmetry group $G_{\mathrm{UV}}$
of the deformed state contains both lattice translations $T_1,T_2$, in addition to time reversal
$\mathcal T$ and physical spin rotations.
Of the point
group operations, we have a reflection $\mathcal{R}$ that exchanges
$r_1\leftrightarrow r_2$ and $A\leftrightarrow B$.
Bond-centered inversion $\mathcal I:(\bm r,A)\leftrightarrow(-\bm r,B)$
also survives, but must be implemented with a particle-hole transformation
\begin{equation}
    f_{\bm r u}\longmapsto
    \eta_u\,i\sigma^y(f_{\bm r u}^\dagger)^T ,
    \label{eq:honey-gauge-conjugation}
\end{equation}
which leaves every physical spin unchanged.
Therefore, the residual point group is generated by $\mathcal R$ and $\mathcal I$; together with $T_1,T_2$, spin rotations,
and $\mathcal T$, these specify $G_{\mathrm{UV}}$.

These symmetries do not require the nodes to stay at
$\bm K_\pm$. 
For example, changing the hopping on the intracell bond
from $t$ to $t_0$, while keeping the other two nearest-neighbor hoppings
equal to $t$, preserves every symmetry.
On the mirror
line $k_1=k_2=K$, the diagonal term still vanishes, but the condition
for a node is now $t_0+2t\cos K=0$. A small change in $t_0$ therefore
moves the valleys to $\pm(K,K)$ without gapping them. 
As discussed earlier, this is a spatial $SO(6)$ current in the IR.
We set $t_0=t$
below to isolate the effect of interest: any change in the monopole
momentum then occurs without a change in the valley momenta.
\subsection{Symmetry action on the Dirac fermions}
\label{sec:honey-dirac}

To find the explicit form of the symmetry embedding, we first define the low-energy QED$_3$ theory. 
Let $\rho^a$, $\nu^a$,
and $\sigma^a$ denote Pauli matrices acting on the two-component
orbital (Lorentz), valley, and physical spin indices, respectively. From knowledge of the low-energy eigenstates in Appendix~\ref{app:psg},
the microscopic symmetries can be read off from
Eq.~\eqref{eq:honey-carriers}. With the coordinate transformations
understood, the internal actions of \(\varphi(G_{\mathrm{UV}})\) are
\begin{align}
    T_1,T_2:\quad &\psi\longmapsto e^{\frac{2\pi i}{3}\nu^z}\psi ,
    \nonumber\\
    \mathcal{R}:\quad &\psi\longmapsto \rho^x\nu^z\psi ,
    \nonumber\\
    \mathcal T:\quad&
    \psi \longmapsto \rho^y(i\sigma^y)(i\nu^y)\psi,
    \nonumber\\
    \mathcal{I}:\quad
    &\psi\longmapsto \rho^y(i\sigma^y)i\nu^z
                       (\psi^\dagger)^T ,
    \label{eq:honey-dirac-symmetries}
\end{align}
where physical spin rotations
act on $\psi$ in the fundamental representation. Both translations
have the same internal matrix because either lattice translation increases
$r_1+r_2$ by one.
One can check that these symmetries forbid all fermion masses.
As mentioned previously, there is a single symmetry-allowed flavor current perturbation corresponding to changing the intracell hopping, leading to a shifting of the Dirac valleys along $k_1=k_2$.
The flux density is chiral, so it is forbidden under time reversal.
However, the spatial flux current is allowed, which in this symmetry embedding must shift the monopole momenta along $k_1=-k_2$.
This manifests as an embedded $U(1)_{\mathrm{top}}$ action under $T_1T_2^{-1}$, which cannot be attributed
to shifting of the Dirac valleys.

As the full operator spectrum at the putative $N_f=4$ QED$_3$
fixed point is not known, we adopt scaling-dimension assumptions
analogous to those in
Refs.~\cite{he_scipost_2022,zhang_scipost_2025} motivated by large-$N_f$ estimations and numerics, taking
higher order fermion composite operators \cite{chester_jhep_2016} and higher charge monopoles \cite{karthik_prd_2024} to be irrelevant.\footnote{For the case we consider, it is actually not necessary to assume higher-charge monopoles are irrelevant, as any operator of nonzero $U(1)_{\mathrm{top}}$ charge will be symmetry forbidden.}
With fermion masses forbidden by the residual symmetries, the
fundamental monopoles
are then the only remaining candidates for relevant destabilizing
perturbations of the IR DSL.

\subsection{Discrete symmetries of the monopoles}
\label{sec:monactions}

We now determine how the microscopic symmetries act on the six
fundamental monopoles. We begin with time reversal $\mathcal T$,
reflection $\mathcal R$, and bond-centered inversion $\mathcal I$, since their action
can be determined without knowing the monopole momentum. All three
reverse the gauge flux,
thus taking a monopole to an
antimonopole.
We first remark the action of $\varphi(\mathcal{T})$ on $\psi$ coincides with the IR time reversal in QED$_3$.

Time reversal supplies a useful starting point because its sign on a
monopole cannot be changed by rephasing the operator. Following
Ref.~\cite{song_prx_2020}, consider adding in the UV a spinful perturbation leading to a weak quantum spin Hall (QSH)
mass for the spinons.
As the
spin Hall mass preserves the IR time reversal, the time
reversal Berry phase for the original system can be calculated for this QSH insulator, which has a reduced flavor symmetry $SO(6)\rightarrow SO(4)\times SO(2)$. 
The two spin projections acquire opposite Chern
numbers, so inserting $2\pi$ gauge flux transfers one unit of spin
and breaks the degeneracy between the six monopoles, singling out a single spin-triplet monopole which carries unit charge under a background of the unbroken $SO(2)$. 
On the helical
edge, the same flux insertion transfers a fermion between the two
counterpropagating modes. 
Time reversal must take this transfer operator
to minus its adjoint, from the properties of the  QSH insulator being a \(\mathbb{Z}_2\) topological insulator. Restoring spin rotation gives
$\mathcal T:\bm S\mapsto-\bm S^\dagger$. The corresponding spin-singlet monopoles are time-reversal
even, $\mathcal T:V_a\mapsto V_a^\dagger$
\cite{song_nat_2019,song_prx_2020}. 
There is a similar physical sign for $\mathcal R \mathcal I$.\footnote{This operation is a
charge-conjugating reflection: it preserves flux and can therefore
have a definite eigenvalue on a monopole. From
Eq.~\eqref{eq:honey-dirac-symmetries}, its action on a spinon is
proportional to $\rho^z(i\sigma^y)(\psi^\dagger)^T$, with no valley
action. It follows that $(\mathcal{RI})^2=-1$ on a single spinon, although
$(\mathcal{RI})^2=1$ on physical local operators. 
As a
QSH flux insertion is even under the charge-conjugating reflection, $RI$ must act trivially on $\bm S$. It also
acts trivially on $V_0$: both $V_0$ and the triplet occupy one zero mode
in each valley, and particle--hole conjugation with $i\sigma^y$ acts
identically on the singly occupied spin doublet in either valley.}

Unlike $\mathcal{RI}$, neither $\mathcal R$ nor $\mathcal I$ alone gives a phase-independent
sign. For a unitary symmetry taking $\mathcal M$ to
$e^{i\alpha}\mathcal M^\dagger$, the redefinition
$\mathcal M\mapsto e^{i\beta}\mathcal M$ shifts $\alpha$ by
$2\beta$. We can choose phases so that the spin singlet $V_0$ is even under
both operations and the triplet has the signs of the
sublattice spin difference. The resulting actions are
\begin{equation}
\begin{array}{c|ccc}
 & V_0 & V_\pm & \bm S \\ \hline
 \mathcal T & V_0^\dagger & V_\pm^\dagger & -\bm S^\dagger\\
 \mathcal R          & V_0^\dagger & V_\mp^\dagger & -\bm S^\dagger\\
 \mathcal I          & V_0^\dagger & V_\pm^\dagger & -\bm S^\dagger .
\end{array}
\label{eq:hother}
\end{equation}
Here, $\mathcal T$ also acts with complex conjugation. 
The exchange
of $V_+$ and $V_-$ under $\mathcal R$, but not under $\mathcal I$, has a simple
zero-mode interpretation. 
The mirror preserves the valley of an
occupied spinon while reversing the flux. In the opposite-flux
sector the adjoint monopole is labeled by the complementary
zero-mode filling (essentially the conjugate representation of the self dual $\bm 6_{SU(4)}$), so the same-valley labels are exchanged.
Inversion additionally turns particles into holes, which leaves the $SU(4)$ index unchanged. 
These discrete
actions persist on turning on $\lambda$. 
The action of translation,
to which we turn next, behaves differently.
\subsection{Translation and monopole momentum}
\label{sec:honey-momentum}

The spin triplet
$\bm S$ is a convenient probe for examining crystal momentum because its two occupied zero modes
form a valley singlet. The valley rotation accompanying either
lattice translation therefore has determinant one on their pair.
The mixed-valley spin singlet $V_0$ has the same property under
translations, as its two valley phases cancel. 
Both branches thus
measure the common IR $U(1)_{\mathrm{top}}$ action of translation.

First, consider the rotation-symmetric reference state at $\lambda=0$.
Writing $(k_1,k_2)$ for
the momentum of the triplet in the primitive translation vector coordinates, we observe that since $C_3$ preserves flux, it must take the
triplet to the same momentum. 
The only possibilities are the zone
center and the two corners $\pm(2\pi/3,2\pi/3)$. 
The mirror gives
a different constraint. It exchanges $k_1$ and $k_2$ but takes the
triplet to its adjoint, whose momentum is $(-k_1,-k_2)$. 
Hence
$k_1=-k_2$ modulo $2\pi$, from which 
a vanishing momentum follows
directly. 
For the singlet $V_0$ at the zone
center, $C_3$ and $\mathcal I$ commute up to a translation, which acts
trivially there. 
Since $\mathcal I$ takes $V_0$ to its adjoint, its $C_3$
eigenvalue must be real.
Together with Eq.~\eqref{eq:hother}, this identifies
$V_0+V_0^\dagger$ as a symmetry-allowed relevant perturbation of the
parent honeycomb DSL.

Upon turning on $\lambda$, the common momentum is now allowed to take the form
$\bm{k}_{\mathcal{M}}=({k}_{\mathcal{M}},-{k}_{\mathcal{M}})$. To determine whether it actually moves, we
use the relation between the momentum of a $2\pi$ flux and the
gauge-charge polarization of the spinon bands \cite{song_prr_2021}.
With the conventions of Sec.~\ref{sec:current-perturbations},
$(k_1,k_2)=2\pi(-P_2,P_1)$, and a weak QSH regulator selects the triplet flux
state and gaps the bands. We sum the occupied-band polarizations
of the two spin projections before taking the regulator to zero.
On the branch through the reference state, $P_1=P_2$ and
${k}_{\mathcal{M}}=-2\pi P_1$.

The response for the DSL ansatz considered
here is especially simple. Including the $\lambda$ perturbation in the Bloch Hamiltonian $h_h=\bm d\cdot\bm{\rho}$ gives
\begin{align}
    d_z&=2\lambda D,\qquad
    E_{\lambda}
    =\sqrt{t^2|f|^2+4\lambda^2 D^2}
    \label{eq:honey-epsilon-energy},\\
    f(\bm k)&=1+e^{ik_1}+e^{-ik_2},\quad
        D(\bm k)=\cos k_1-\cos k_2 .     
\end{align}
\begin{figure}[!tbp]
\centering
\includegraphics[width=0.5\textwidth]{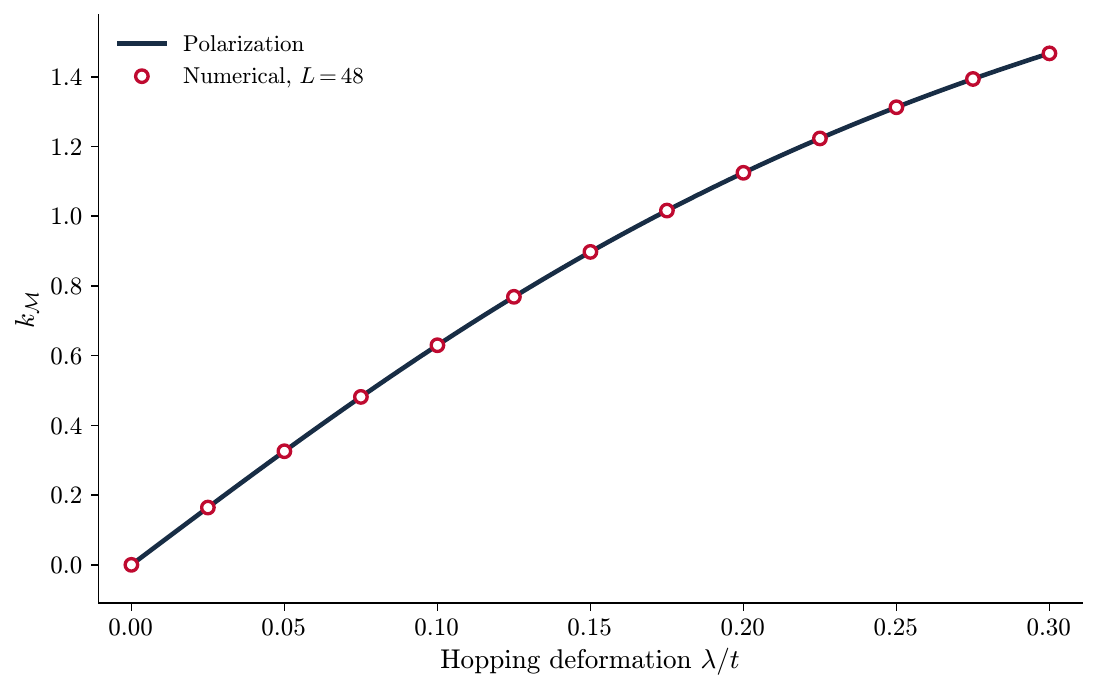}
\caption{Monopole momentum plotted against the lattice deformation $\lambda/t$, calculated both analytically and numerically.}
\label{fig:phases}
\end{figure}
Varying $\lambda$ still changes only the $z$ component
of the Bloch Hamiltonian: $\partial_\lambda\bm d=(0,0,2D)$.
Evaluating the mixed Berry curvature then gives (see Appendix~\ref{app:pol}) the polarization response
\begin{equation}
    \frac{\partial {k}_{\mathcal{M}}}{\partial\lambda}
    =2\pi t^2\left\langle
      \frac{D^2}{E_{\lambda}^{\,3}}
      \right\rangle_{\mathrm{BZ}}>0,
    \qquad k_{\mathcal{M}}(0)=0 ,
    \label{eq:honey-momentum-response}
\end{equation}
where $\langle\cdot\rangle_{\mathrm{BZ}}$ is the normalized
Brillouin-zone average.
Integration gives
\begin{equation}
    {k}_{\mathcal{M}}(\lambda)
    =2\pi\lambda\left\langle
       \frac{D^2}{|f|^2 E_{\lambda}}
      \right\rangle_{\mathrm{BZ}} .
    \label{eq:km}
\end{equation}

The remaining monopole momenta now follow by restoring the valley
phases of the occupied zero modes. 
Labeling the same-valley branches by their momentum offsets,
we obtain
\begin{align}
    \bm k(V_0)=\bm k(\bm S)&=({k}_{\mathcal{M}},-{k}_{\mathcal{M}}),\nonumber\\
    \bm k(V_\pm)&=({k}_{\mathcal{M}},-{k}_{\mathcal{M}})
        \ \pm\frac{2\pi}{3}(1,1)
        \pmod{2\pi}.
    \label{eq:hsix}
\end{align}
The deformation thus provides an explicit example of continuously inequivalent symmetry embeddings that cannot be distinguished by examining the projective action of translations on the Dirac fermions alone. 
In particular, the internal action of \(T_1T_2^{-1}\), which is trivial in the $\lambda=0$ state,
becomes a nontrivial element of \(U(1)_{\mathrm{top}}\), which cannot be absorbed by a redefinition of the infrared operators.

Figure~\ref{fig:phases}
compares the polarization result with the microscopic calculation obtained from explicitly threading $2\pi$ flux on the torus, described in Appendix~\ref{app:flux}.

At $\lambda=0$, a uniform coupling to $V_0+V_0^\dagger$ is allowed.
At small nonzero $\lambda$, precisely the same operator carries
nonzero crystal momentum, and none of the other fundamental
monopoles can replace it as a uniform perturbation as they also carry crystal momentum.
As the remaining symmetry-allowed flux-neutral perturbations are irrelevant by our assumptions, the IR DSL can be a stable phase in the presence of nonzero $\lambda$.

\section{Obstruction on the square lattice from charge-conjugating translations}
\label{sec:staggered-obstruction}

It is instructive to contrast our honeycomb construction with
the conventional square lattice staggered-flux DSL
\cite{affleck_prb_1988,hermele_prb_2004,song_nat_2019,
song_prx_2020}.
For deformations preserving its projective translation structure, we find that translations alone obstruct the continuous unpinning of monopole momentum, even when the fourfold rotation is broken.

The distinction originates from the symmetry embedding of
lattice translations. In the conventional staggered-flux
ansatz, neighboring plaquettes carry opposite gauge
fluxes \cite{hermele_prb_2005}. A lattice translation exchanges these plaquettes
and must subsequently be accompanied by gauge-charge
conjugation. In particular, both translations reverse the
emergent gauge flux \cite{song_prx_2020}:
\begin{equation}
    T_i:\quad
    q_{\mathrm{top}}\longmapsto-q_{\mathrm{top}},
    \qquad i=x,y.
    \label{eq:sf-charge-conjugation}
\end{equation}
As
UV translations preserve spatial orientation but
conjugate gauge charge, the entire topological current
changes sign,
\begin{equation}
    T_i:\quad
    j_{\mathrm{top}}^\mu
    \longmapsto-j_{\mathrm{top}}^\mu .
    \label{eq:sf-current-transformation}
\end{equation}
Therefore, a uniform source $\delta\mathcal L
    =i b_j j_{\mathrm{top}}^j$
is forbidden by both lattice translations, regardless
of whether $C_4$ rotation is preserved, and breaking rotation cannot generate the flat spatial
$U(1)_{\mathrm{top}}$ source responsible for the
continuously varying monopole momentum in Section~\ref{sec:honey}.

The same obstruction can be understood directly from
the monopole transformations under $\varphi(G_{\mathrm{UV}})$.
Consider a monopole component $\mathcal M$ that is
preserved by the flavor component of both translations.
The most general translation actions
on this monopole are
\begin{equation}
    T_i:\quad
    \mathcal M\longmapsto
    e^{i\alpha_i}\mathcal M^\dagger .
    \label{eq:sf-monopole-translations}
\end{equation}
Because the microscopic translations commute on
gauge-invariant local operators, their actions must obey
\begin{equation}
    e^{2i(\alpha_x-\alpha_y)}=1,
    \qquad
    \alpha_x-\alpha_y=0,\pi
    \pmod{2\pi}.
    \label{eq:sf-phase-constraint}
\end{equation}
A common shift of $\alpha_x$ and $\alpha_y$ is not
physical: it can be absorbed into a redefinition
$\mathcal M\to e^{i\beta}\mathcal M$.
The relative phase, in contrast, is restricted to
discrete values by the translation algebra.

The monopole quantum numbers show what remains at zero momentum.
In the conventional phase choice, the spin-singlet monopole $V_2$
transforms as
\begin{equation}
 T_x,T_y:\quad V_2\longmapsto -V_2^\dagger .
 \label{eq:sf-trivial-monopole}
\end{equation}
Hence $\operatorname{Im}V_2$ lies at $\Gamma$, while
$\operatorname{Re}V_2$ carries momentum $(\pi,\pi)$.
The former is invariant under all microscopic symmetries of the
staggered-flux state~\cite{alicea_prb_2008,song_nat_2019,
song_prx_2020,zhang_scipost_2025}.

Notably, $\operatorname{Im}V_2$ is the only Hermitian component at
momentum $\bm\Gamma$ among the three fundamental spin-singlet monopoles and
their adjoints. Under a sufficiently small deformation that preserves
spin rotation and translations and acts within this multiplet, this
component must remain at $\bm\Gamma$: moving it to a nearby nonzero
$\bm k$ would require a second component to move to $-\bm k$.
The invariant combination may change within the multiplet ($V_2$, $V_2^{\dagger}$), but a
translation-invariant singlet persists.
On the honeycomb lattice, both Hermitian
components of the parent translation-singlet monopole lie at
$\Gamma$.
Its two opposite-charge components can therefore acquire
opposite momenta when rotation is broken.

The obstruction to this phenomenon thus depends on how translations act on the emergent
gauge field.
We remark that the $SU(2)$ square lattice $\pi$-flux ansatz does admit $U(1)$
descendants in which both lattice translations preserve gauge flux.
For example, a weak uniform real hopping along the axial third-neighbor
bonds of the $\pi$-flux ansatz selects a $U(1)$ gauge subgroup and
preserves charge under both lattice translations. This hopping adds
a scalar term to the spinon Bloch Hamiltonian.
Finding a natural microscopic realization of such
an alternative square-lattice symmetry embedding
for the DSL remains an interesting direction for future work.

\section{LSMOH Anomalies and deformable symmetry embeddings}
\label{sec:lsm-anomaly}
The contrast between the honeycomb and square-lattice constructions can be formulated in the anomaly-matching language introduced in Section~\ref{sec:embedding} by checking how each DSL satisfies the pullback condition of Eq.~\eqref{eq:anomaly-match}.

We start with the formulation of the IR $N_f=4$ QED$_3$ anomaly. Including time reversal, we write
the symmetry group as \(O(6)_{\mathcal{T}}\times O(2)_{\mathcal{T}}\),\footnote{The complete anomaly for the faithful IR symmetry group, Eq.~\eqref{eq:g_ir_faithful} is not known. Instead, using a duality to
consider the QED$_3$ CFT as a Stiefel liquid, we will work with the lifted symmetry group for simplicity.} which acts on the flavor and $U(1)_{\mathrm{top}}$ charge, respectively.
Let \(E\) and \(F\) be their corresponding rank-six  and rank-two real bundles.
The IR anomaly polynomial, valued in $H^4(BG_{\mathrm{IR}},\mathbb{Z}_2)$, is given by \cite{zou_prx_2021,ye_scipost_2022}
\begin{equation}
\begin{aligned}
&\Omega_{\mathrm{IR}}(E,F)
=w_4(E)
+w_2(E)\bigl[w_2(F)+w_1(F)^2\bigr]\\
&+w_2(F)^2+w_2(F)w_1(F)^2+w_1(F)^4,
\end{aligned}
\label{eq:ir_anom_poly}
\end{equation}
with \(w_1(E)+w_1(F)=\xi\). Here \(\xi\) records spacetime orientation reversal. 
After treating crystalline symmetries as internal background symmetries, \(\xi=t+r\) for time reversal and reflection.

The physical anomaly is not the mod-two polynomial itself, but rather
\begin{equation}
\mathcal A_{\mathrm{IR}}=i_*[\Omega_{\mathrm{IR}}],
\quad
i:\mathbb Z_2\longrightarrow U(1)_\xi,
\quad i(a)=(-1)^a,
\end{equation}
with values in $H^4(BG_{\mathrm{IR}},U(1)_\xi)$,
induced by the coefficient map taking \(\Omega_{\mathrm{IR}}\) to its anomaly inflow form \(\exp(i\pi\int\Omega_{\mathrm{IR}})\).  Since the induced map $i_*$ need not be injective, a nonzero mod-two expression can describe a trivial physical anomaly.

A useful sufficient test for the pulled-back anomaly to be trivial is provided by the twisted Steenrod operation, $\mathfrak{S}^1_{\xi}$, which obeys
\begin{equation}
\mathfrak{S}^1_\xi(a)=Sq^1(a)+\xi\smile a,
\qquad
 i_*\mathfrak{S}^1_\xi(a)=0.
 \label{eq:twisted_sq}
\end{equation}
Thus a contribution in the image of $\mathfrak{S}^1_\xi$ is removable by a local counterterm. 
\subsection{Honeycomb lattice spin liquid}
Write \(s=w_2(\mathcal S)\) and \(u=w_3(\mathcal S)=Sq^1s\), where \(\mathcal S\) is the physical \(SO(3)\) spin bundle. The degree-one classes \(t,r,c\) denote the $\mathbb{Z}_2$ classes for time reversal, reflection \(\mathcal R\), and inversion \(\mathcal I\), respectively.
For the deformed honeycomb lattice, the lattice LSMOH anomaly is trivial, as a product of singlets on the intracell \(A\)–\(B\) bonds preserves all UV symmetries.

In the \(O(2)_{\mathcal T}\) factor, the translations act as rotations, while \(\mathcal R\) and \(\mathcal I\) act as the reflection \(\operatorname{diag}(1,-1)\). Time reversal acts trivially on this factor.
Let us denote $L_z$ as the real line bundle with $w_1(L_z)=z$.
At \(k=0\) we have \(F=\bm1\oplus L_{r+c}\), and therefore
\begin{equation}
    w_1(F_k)=r+c,\qquad w_2(F_k)=0,
\end{equation}
where we have used these characteristic classes are invariant under nonzero \(k_{\mathcal M}\), which defines a homotopy of the symmetry embedding.
Therefore, the translation holonomies do not contribute to these characteristic classes.

Using the flavor action derived in Sec.~\ref{sec:monactions}, the complete pullback to Eq.~\eqref{eq:ir_anom_poly} is
\begin{equation}
\begin{aligned}
\varphi_{\lambda}^*\Omega_{\mathrm{IR}}
&=r\bigl(u+ts+t^3\bigr)\\
&=\mathfrak{S}^1_{\xi}\!\left[r(s+t^2)\right].
\end{aligned}
\end{equation}
Its physical anomaly $
i_*\varphi_{\lambda}^*[\Omega_{\mathrm{IR}}]$ vanishes for the entire family of DSLs parametrized by $\lambda$.
The microscopic momentum response in Eq.~\eqref{eq:honey-momentum-response} is thus compatible with anomaly matching.
More details of the pullback are included in
Appendix~\ref{app:lsm-anomaly}.
\subsection{Square lattice spin liquid}
For the conventional staggered-flux state, it suffices to retain the symmetry
\begin{equation}
\mathbb Z^2_{\mathrm{trans}}
\times SO(3)_{\mathrm{spin}}\times\mathbb Z_2^{\mathcal T}.
\end{equation}
Let $x,y\in H^1(B\mathbb Z^2,\mathbb Z_2)$ be the reductions of the integer translation backgrounds, with $x^2=y^2=0$. 
The square lattice hosts the LSMOH anomaly polynomial
\begin{equation}
\Omega_{\mathrm{UV}}=xy(s+t^2),
\qquad \xi=t,
\end{equation}
arising from a spin-$\frac{1}{2}$ (a Kramers doublet) at each unit cell.
Setting $q=x+y$, the real bundle representation of the staggered-flux projective symmetries is
\begin{align}
E_{}&=
(\mathcal S\otimes L_{q+t})
\oplus L_y\oplus L_{q+t}\oplus L_x,\\
F_{}&=\bm1\oplus L_{q+t}.
\end{align}
The pullback is
\begin{equation}
\begin{aligned}
\varphi_{}^*\Omega_{\mathrm{IR}}
&=xy(s+t^2)+tu\\
&=\Omega_{\mathrm{UV}}
+\mathfrak S^1_{\xi}(ts).
\end{aligned}
\end{equation}
Consequently,
\begin{equation}
\varphi^*\mathcal A_{\mathrm{IR}}
=i_*\!\left[xy(s+t^2)\right]
=\mathcal A_{\mathrm{UV}}.
\end{equation}
This matching does not remove the obstruction established in the preceding section, and shows that within the staggered-flux embedding, both translations must transform monopoles into anti-monopoles in order to match the UV anomaly.
There exist flux-preserving algebraic embedding with the same nonzero lattice anomaly and continuously variable translation holonomies (see \cite{ye_scipost_2022} for a comprehensive search), but such embeddings are not continuously connected to the staggered-flux embedding.
\subsection{General conditions for momentum unpinning}
For the DSL and general spin liquids on the lattice, the UV LSMOH anomaly takes the form
\begin{equation}
    \mathcal A_{\mathrm{UV}}=i_*[c_{\mathrm{lattice}}\smile\eta],
\qquad \eta=s+t^2
\end{equation}
where the local degrees of freedom  are half-odd-integer Kramers spins.
The lattice class $c_{\mathrm{lattice}}$ includes lattice space group contributions.
Unpinning a previously symmetry-allowed relevant operator requires a continuous family $\lambda$ of genuinely inequivalent symmetry embeddings satisfying the group relations and projective symmetry group.
More precisely, the bundle embeddings parameterized by $\lambda$ generally form a homotopy, so their characteristic classes and anomaly pullbacks remain unchanged.

Anomaly matching thus constrains the homotopy class of an embedding, while phase stability can vary within that class.
We observe that the converse is generally not true
\begin{equation}
\varphi_0^*\mathcal A_{\mathrm{IR}}
=\varphi_1^*\mathcal A_{\mathrm{IR}}
\quad\not\Longrightarrow\quad
\varphi_0\simeq\varphi_1,
\end{equation}
as can be seen from the staggered-flux spin liquid, which realizes the same UV anomaly without being continuously connected to the $\pi$-flux state's symmetry embedding.

We can make this picture more mathematically precise by describing these symmetry embeddings as cohomology classes \cite{brown_book_1982} of deformations of a fixed reference symmetry embedding.
As it is most relevant to the DSL, we make the simplifying assumption that lattice symmetry breaking only affects the symmetry embedding into the $U(1)_{\mathrm{top}}$ subgroup of the full IR symmetry.
From the embedding $\varphi_0$, which is simply the restriction to $H$ of the $G_{\mathrm{UV}}$ embedding at $\lambda=0$, we can imagine an entire family of consistent candidate embeddings that change the infrared $U(1)_{\mathrm{top}}$ action
\begin{equation}
\varphi_\beta(g)=U\bigl(\beta(g)\bigr)\varphi_0(g),
\qquad g\in H,
\end{equation}
where $U(\alpha)=e^{i\alpha q_{\mathrm{top}}}\in U(1)_{\mathrm{top}}$. For a general symmetry operation $g$ that may not commute with $U(1)_{\mathrm{top}}$,
\begin{equation}
\varphi_0(g)U(\alpha)\varphi_0(g)^{-1}
=
U\bigl(\varsigma(g)\alpha\bigr),
\qquad \varsigma(g)=\pm1.
\end{equation}
Multiplication becomes 
\begin{equation}
\varphi_\beta(g)\varphi_\beta(h)
=U(\beta(g))
  U\bigl(\varsigma(g)\beta(h)\bigr)
  \varphi_0(gh).
\end{equation}
Therefore, we must have
\begin{equation}
\beta(gh)
=
\beta(g)+\varsigma(g)\beta(h)
\pmod{2\pi}.
\label{eq:consistency_beta}
\end{equation}
Under the differential
\begin{equation}
(d^1_\varsigma\beta)(g,h)
=
\varsigma(g)\beta(h)-\beta(gh)+\beta(g),
\end{equation}
Eq.~\eqref{eq:consistency_beta} defines a collection of cocycles $Z^1_{\varsigma}=\ker d_{\varsigma}^1$.
We want to quotient out by $U$'s that simply change the overall phase convention of the monopoles,
\begin{align}
\varphi_\beta(g)&\mapsto
U(\gamma)\varphi_\beta(g)U(-\gamma)\nonumber\\\implies
\beta(g)&\mapsto
\beta(g)+\bigl(1-\varsigma(g)\bigr)\gamma.
\end{align}
Calling the above set of coboundaries $B^1_{\varsigma}$,
the consistent assignment of $U(1)_{\mathrm{top}}$ phases up to global phase conventions is then given by 
\begin{equation}
H^1\left(H,U(1)_\varsigma\right)=\frac{Z^1_{\varsigma}}{B^1_{\varsigma}}.
\end{equation}
For the honeycomb lattice DSL, we can find that
\(
\varsigma(T_1)=\varsigma(T_2)=+1.
\)
The group relation \(T_1T_2=T_2T_1\) does not place any nontrivial constraints on $\beta(T_i)$, so 
\begin{equation}
H^1(\mathbb Z^2_{\mathrm{trans}},U(1))\simeq U(1)\times U(1),
\end{equation}
which is a two parameter family of continuous symmetry embedding deformations. Adding the reflection symmetry constrains $\beta(T_1)=-\beta(T_2)$, reduces 
\begin{equation}
H^1(\mathbb{Z}_{\mathrm{trans}}^2\rtimes \mathcal{R},U(1))=U(1),\quad \varsigma(\mathcal{R})=-1.    
\end{equation}
Inversion and time reversal only lead to additional discrete $\mathbb{Z}_2$ factors. The continuous $U(1)$ part is exactly what we examined through the microscopic Hamiltonian and parton framework in Section~\ref{sec:honey}.

For the conventional staggered-flux DSL, $\varsigma(T_i)=-1$, and the group relations impose $2(\beta(T_x)-\beta(T_y))=0$ modulo $2\pi$, as we found in Section~\ref{sec:staggered-obstruction}.
The result is that 
\begin{equation}
H^1(\mathbb{Z}^2_{\mathrm{trans}},U(1)_\varsigma)\simeq\mathbb Z_2. 
\end{equation}
Therefore, only a discrete relative translation twist remains, and there is no continuous momentum unpinning.

The simple formulation above is generally applicable whenever the IR symmetry group contains an abelian normal subgroup and we can fix the symmetry embedding after quotienting out by $A$, 
\begin{equation}
H\longrightarrow G_{\mathrm{IR}}/A.
\end{equation}
Given a reference lift $\varphi_0:H\longrightarrow G_{\mathrm{IR}}$, every lift with the same induced quotient action differs from $\varphi_0$ by an $A$-valued factor, $
\varphi(g)=a(g)\varphi_0(g)$, from which the family of such lifts modulo conjugation by $A$ is classified exactly by $H^1(H,A)$. Continuous elements of $H^1(H,A)$ then lead to homotopic maps of classifying spaces that are consistent with anomaly matching.

We remark that a similar formalism has been considered in a different context \cite{antinucci_arxiv_2023},
where inequivalent prescriptions for coupling a symmetry to background gauge fields can give rise to distinct
anomalies. \section{Correlation signatures}
\label{sec:stability}
\subsection{A spin signature of the moving monopole}
\label{sec:hc-signature}
\begin{figure}[!tbp]
\centering
\includegraphics[width=.4\textwidth]{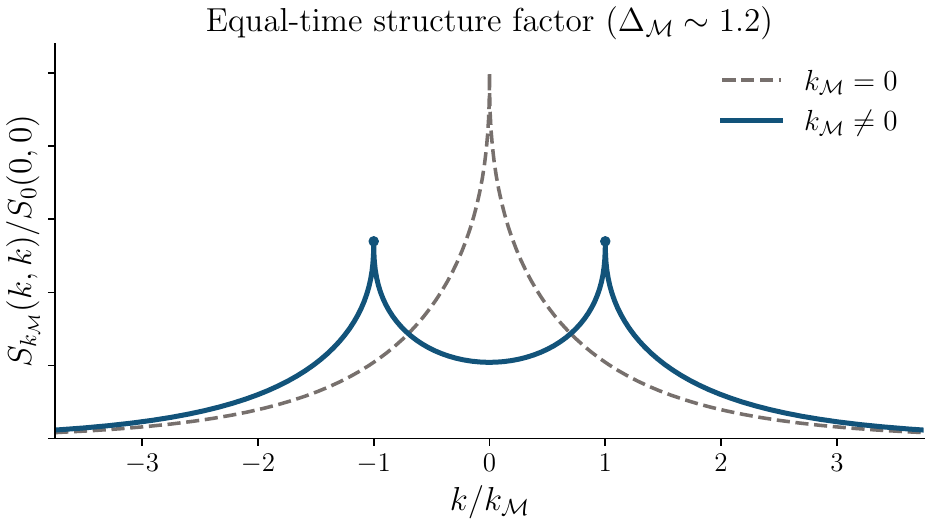}
\caption{Schematic illustration of the expected nonanalyticities in the spin structure factor due to the monopole crystal momenta.}
\label{fig:spin_correlation}
\end{figure}
The momentum unpinning in Eq.~\eqref{eq:hsix} can be probed directly through a spin correlation. 
On the honeycomb lattice, consider the spin difference on the intracell
bond,
\begin{equation}
    \bm N_{\bm r}=\bm S_{\bm r A}-\bm S_{\bm r B},
    \qquad
    S_N(\bm k)=\sum_{\bm r}e^{-i\bm k\cdot\bm r}
    \langle\bm N_{\bm r}\cdot\bm N_{\bm 0}\rangle .
    \label{eq:neel}
\end{equation}
The minus sign selects the spin channel odd under sublattice exchange.
Both $R$ and $I$ exchange the sublattices and take $(k_{\mathcal{M}},-k_{\mathcal{M}})$ to
$(-k_{\mathcal{M}},k_{\mathcal{M}})$. Together with time reversal, their actions in
Eq.~\eqref{eq:hother} allow the expansion
\begin{equation}
    \bm N_{\bm r}=\bm N_{\mathrm{IV}}(\bm r)
    +C\left( e^{i{k}_{\mathcal{M}}(r_1-r_2)}\bm{\mathcal M}(\bm r)
    +\mathrm{h.c.}\right)+\cdots .
    \label{eq:match}
\end{equation}
Here, we have used $\bm{\mathcal M}$ to label the spin triplet monopoles $\bm{S}$ and $\bm N_{\mathrm{IV}}$ is the smooth intravalley bilinear, which
carries zero momentum, and $C$ is a real, nonuniversal coefficient. 
From symmetry considerations, we expect $C\ne 0$,
in which case the equal-time monopole contribution in the long distance regime is
\begin{equation}
    \langle N^a_{\bm r}N^b_{\bm 0}\rangle_{\mathcal{M}}
    \sim \delta^{ab}
    \frac{\cos({k}_{\mathcal{M}}(r_1-r_2))}{|\bm r|_*^{2\Delta_{\mathcal{M}}}},
    \label{eq:spin}
\end{equation}
where $\Delta_{\mathcal{M}}$ is the monopole scaling dimension and $|\bm r|_*$ is a rescaled distance using the Dirac dispersion. 
Thus, the structure factor $S_N$ can have two nonanalytic
features at $\pm({k}_{\mathcal{M}},-{k}_{\mathcal{M}})$ while retaining a bilinear contribution
at the zone center. 
The specific type of nonanalyticity, (whether it is a logarithmic divergence, a power law, or cusp) varies with $\Delta_{\mathcal{M}}$ so it can also provide an indirect probe of $\Delta_{\mathcal{M}}$.
For $\Delta_{\mathcal{M}}\sim 1.2\in (1,3/2)$ as was found in Monte Carlo studies \cite{karthik_prd_2019}, we expect a finite cusp in the static structure factor with a divergent derivative around $\pm k_{\mathcal{M}}$, which we show in Figure~\ref{fig:spin_correlation}.

As this mechanism is quite general, one can consider the behavior for other values of $\Delta_{\mathcal{M}}$, which may be applicable to different IR CFTs.
For $\Delta_{\mathcal{M}}$ an integer, we have the spin structure factor scaling as \((\delta k)^{2\Delta_{\mathcal M}-2}\log(\Lambda/\delta k)\), while for general $\Delta_{\mathcal{M}}$  the structure factor diverges with a power law for \(\Delta_{\mathcal M}<1\), logarithmically at \(\Delta_{\mathcal M}=1\), and remains finite for \(\Delta_{\mathcal M}>1\).

Furthermore, if we allow a nonzero frequency, the dynamical spin structure factor will have a critical low-energy continuum centered at the continuously unpinned $\bm{k}_{\mathcal{M}}$. 
Defining $\Omega_{\bm q}^2=v_X^2q_X^2+v_Y^2q_Y^2$ in terms of the Dirac dispersion, we have
\begin{equation}
S_N(\bm q,\omega)
\sim
\Theta(\omega)\,
\Theta\!\left(\omega^2-\Omega_{\bm q}^2\right)
\left(\omega^2-\Omega_{\bm q}^2\right)^{\Delta_{\mathcal M}-3/2},
\end{equation}
in terms of the distance $\bm q$ away from $\bm{k}_{\mathcal{M}}$.
Upon varying $\lambda$, these centers will move while the momenta of the flux-neutral bilinear channels remain fixed.
\subsection{Competing length scales}
While we have shown an arbitrarily small distortion changes the monopole quantum numbers, our results do not guarantee that turning on an arbitrarily small distortion $\lambda$ can drive a previously ordered microscopic magnet immediately into a stable DSL.
Whether a microscopic spin Hamiltonian realizes the DSL is a dynamical question dependent on the specific UV.

To address this, fix a $\varphi(G_{\mathrm{UV}})$ singlet monopole ($\mathcal{M}$) in the undistorted state for which a uniform
monopole fugacity $y_0$ is symmetry allowed.
Adding in the distortion $\lambda$ shifts the monopole momentum to \(\bm{k}_{\mathcal{M}}\), so monopole tunneling events centered at different unit cells acquire relative phases. 
Writing \(\mathcal M(x)\) for the slowly varying monopole field, the sum over event locations gives
\begin{equation}
S_{\mathcal{M}}=y_0a^{\Delta_{\mathcal{M}}-3}\int d\tau\,d^2\bm r\,
e^{i\bm{k}_{\mathcal{M}}\cdot\bm r}\mathcal M(\tau,\bm r)
+\mathrm{h.c.}
\end{equation}
Here, $a$ is a short-distance scale and velocities have been absorbed in the coordinates.
At \(\bm{k}_{\mathcal{M}}=0\), the contributions from all unit cells add with the same phase. For small nonzero \(\bm{k}_{\mathcal{M}}\), they still add coherently over distances much shorter than $\xi_k\sim1/|\bm{k}_{\mathcal{M}}|$, but cancel upon averaging over much larger distances. 
We can compare the distance over which this cancellation sets in with the distance over which the monopole fugacity would grow strong at zero momentum, $\xi_{\mathrm{strong}}$.

As $\Delta_{\mathcal{M}}<3$, we consider the limit $|y_0|\ll1$, and $a|\bm{k}_{\mathcal{M}}|\ll1$, measuring the mismatch $\bm{k}_{\mathcal{M}}$ from the nearest reciprocal vector. Under a renormalization rescaling by $e^\ell$, the linearized flow about the noncompact theory gives
\begin{equation}
 |y(\ell)|\simeq |y_0|e^{(3-\Delta_{\mathcal{M}})\ell},\qquad
 a|\bm{k}_{\mathcal{M}}(\ell)|\simeq a|\bm{k}_{\mathcal{M}}|e^\ell,
\end{equation}
from which we have $\xi_{\mathrm{strong}}\sim a|y_0|^{-1/(3-\Delta_{\mathcal{M}})}$.
If $\xi_{k}\ll\xi_{\mathrm{strong}}$, the fugacity at the onset of oscillations is only
\begin{equation}
 |y|\sim \frac{|y_0|}{(a|\bm{k}_{\mathcal{M}}|)^{3-\Delta_{\mathcal{M}}}}\ll1 .
\end{equation}
Blocks larger than $\xi_{k}$ average away monopole tunneling while the fugacity is still weak, cutting off the growth of the perturbation.
If instead $\xi_{\mathrm{strong}}\ll\xi_{k}$, the fugacity can grow strong before a block resolves the shifted momentum.
As a result, monopole unpinning at arbitrarily small $\lambda$
may not flow to deconfinement at a fixed $y_0$.
At fixed nonzero bare fugacity, our weak-coupling argument accordingly leaves a neighborhood of the symmetric point in which confinement may preempt the stable DSL depending on the microscopic realization.

\section{Exact emergence of topological symmetry from lattice translations}
\label{sec:emergent}
Ordinarily, the emergence of \(U(1)_{\mathrm{top}}\), or any continuous symmetry, in the IR relies on the \textit{dynamical} irrelevance of symmetry-breaking perturbations. Here, its emergence instead has a purely \textit{kinematic} origin.
Observe that under \(T_1T_2^{-1}\), the internal translation phase of any charge-$q$ local operator is \(e^{2ik_{\mathcal{M}}q}\).
For generic irrational \(k_{\mathcal{M}}/\pi\), a spatially uniform perturbation can therefore carry only \(q=0\).

Equivalently, repeated translations generate a dense subgroup of flux rotations, and invariance under this subgroup enforces the full \(U(1)_{\mathrm{top}}\) symmetry of the infrared action. This kinematic selection rule is a higher-dimensional version of the one in a spinless Luttinger liquid at irrational filling, where transferring \(m\) particles between the two Fermi points carries momentum \(2mk_F\).
At irrational filling and finite $m$, $2mk_F$ does not conserves lattice crystal momentum \cite{else_prx_2021}, and umklapp scattering is forbidden, leading to an exact chiral $U(1)$ symmetry.

The monopole momentum
also
determines how monopoles respond to a lattice dislocation.
Taking a lattice dislocation with Burgers vector
$\bm B=\bm a_1-\bm a_2$,
the phase acquired by a monopole encircling this dislocation is given by
(this translation
acts trivially on the valley index because both Dirac nodes lie on
$k_1=k_2$)
\begin{equation}
  \mathcal M_q(r,\phi+2\pi)
  = e^{2iqk_{\mathcal{M}}}\,\mathcal M_q(r,\phi),
  \label{eq:dislocation-monopole-twist}
\end{equation}
with $\phi$ parametrizing the angle around the core.
Thus varying the hopping deformation tunes the monopole boundary
condition around a dislocation of fixed Burgers vector.

A static dislocation may flow to a
scale-invariant line defect in the infrared,
and our construction offers a way to study how a defect responds to a
continuously tunable boundary condition in a critical spin liquid.
A concrete simulation could compare two dislocation realizations with the same Burgers vector and residual symmetries,
and measure the long-time decay of the monopole contribution to bond
correlations near each core. 
Agreement of the decay exponents would
provide evidence for a common infrared defect. 
Varying $\lambda$ would then allow one to ask whether the
defect remains in the same universality class or undergoes a local
transition within the bulk Dirac spin liquid.

This question has been examined for Dirac fermions, where it was shown that scattering at the dislocation core can lead to distinct defect fixed points \cite{barkeshli_prx_2026}. 
Recent work \cite{tang_arxiv_2026} has also numerically studied a continuously tunable \(U(1)\) twist at the three-dimensional \(O(2)\) Wilson–Fisher fixed point and resolved defect operators with fractional angular momentum about the defect line.
It would be worthwhile to extend these studies to analyze how crystalline gauge fields can interplay with DSL criticality.

\section{Conclusion and outlook}
\label{sec:conclusion}

In this work, we have demonstrated a mechanism by which symmetry protection of a critical theory can be continuously engineered without changing its underlying conformal behavior.
While we have showcased this phenomenon in a mean field spinon ansatz,
the monopole momenta are independent of the free-spinon approximation once the infrared symmetry embedding is specified. Interactions will generally only serve to renormalize the relation between microscopic deformation and monopole momentum.

An important next step is to identify microscopic spin Hamiltonians that could realize this mechanism and establish whether an extended stable DSL phase can emerge.
Candidates for microscopic models include frustrated honeycomb models with anisotropic further-neighbor exchanges, multispin interactions that break threefold rotation, and lattice phonon effects \cite{seifert_nat_2024,ferrari_prb_2024}. 
All of these cases, we have considered in the clean limit, as the DSL generally becomes more fragile in the presence of disorder \cite{dey_prb_2020}.
Variational Monte Carlo calculations of Gutzwiller-projected parton wavefunctions \cite{ferrari_prb_2017}, complemented by density-matrix renormalization group and tensor-network studies \cite{zhu_prl_2013,gong_prb_2013}, could determine whether such deformations stabilize a gapless phase against competing ordered states.
Experimentally, programmable quantum simulators, including dipolar Rydberg atom arrays and optical lattices, offer a promising setting for engineering the required interactions and measuring their spin correlations \cite{bornet_arxiv_2026,chalopin_prl_2025}. In either setting, a central question is whether the momentum-induced suppression of monopoles can occur before their proliferation drives confinement.

Our results also suggest several research directions beyond the stabilization of the DSL itself. 
Given the cohomological framework in Section~\ref{sec:lsm-anomaly}, which addresses deforming symmetry embeddings with an IR normal abelian symmetry subgroup, an open problem is a systematic classification of homotopic microscopic symmetry embeddings into a general IR CFT and symmetry group.
Even within a single class of embeddings, in which the anomaly is invariant, 
continuously varying microscopic parameters may lead to distinct stability conditions and thereby provide new routes to realizing stable critical phases of quantum matter.

Moreover, it would be interesting to explore analogous symmetry breaking mechanisms in other critical gauge theories, including bosonic QED$_3$ and theories of deconfined quantum criticality \cite{senthil_prb_2004,ye_scipost_2022}, to understand more generally when reducing microscopic symmetry can protect emergent criticality.
Finally, tuning the monopole momentum between commensurate and incommensurate values provides a general setting for studying confinement transitions in gauge theories controlled by higher-charge monopoles.
Whether these commensurate perturbations become relevant and what ordered states they produce for differing IR field theories are fruitful questions for future work.

\section*{Acknowledgments} 
Many thanks to Xue-Yang Song for discussions and feedback.
This work is supported by a grant from the Department of Energy (DE-SC0026112) under the Early Career Research Program awarded to Prof. Debanjan Chowdhury.
The author acknowledges the use of AI tools (ChatGPT) to aid in the calculations and numerical simulations.
\appendix

\section{Projective symmetry groups and low-energy Dirac Hamiltonian}
\label{app:psg}

\subsection{Honeycomb lattice DSL}
To find the spectrum of Eq.~\eqref{eq:hh}, we
write $k_i=\bm k\cdot\bm a_i$ and use the Fourier convention
$f_{\bm r u}=N_c^{-1/2}\sum_{\bm k}e^{i\bm k\cdot\bm r}f_{\bm k u}$,
where $N_c$ is the number of cells. In the $(A,B)$ basis, the Bloch
Hamiltonian for either spin is
\begin{align}
    h_h(\bm k)&=
    \begin{pmatrix}
        2\lambda D(\bm k) & t f^*(\bm k)\\
        t f(\bm k)        & -2\lambda D(\bm k)
    \end{pmatrix},\\
        f(\bm k)&=1+e^{ik_1}+e^{-ik_2},\quad
        D(\bm k)=\cos k_1-\cos k_2 .
            \label{eq:honey-bloch}
    \end{align}
The two bands have energies
$E_\pm=\pm\sqrt{t^2|f|^2+4\lambda^2D^2}$.
The nearest-neighbor term vanishes only at
$\bm K_\pm=\pm(2\pi/3,2\pi/3)$ in $(k_1,k_2)$ coordinates.
The deformation vanishes there as well: $D$ is odd under
$k_1\leftrightarrow k_2$, while both nodes lie on $k_1=k_2$.
It changes the slope of each cone rather than opening a gap or
displacing its tip. In fact, writing $p_i=k_i-K_{\pm,i}$ and
$p_\pm=p_1\pm p_2$, we find
\begin{equation}
    E^2=\frac{3t^2}{4}p_+^2+
    \left(\frac{t^2}{4}+3\lambda^2\right)p_-^2
    +O(|\bm p|^3).
    \label{eq:honey-dispersion}
\end{equation}
Thus the two valleys remain linearly dispersing and, together with
physical spin, give the four Dirac flavors of Sec.~\ref{sec:qed3-monopoles}.
Expanding
the lattice spinor $F_{\bm r}=(f_{\bm r A},f_{\bm r B})^T$ near
$\bm K_{\pm}$ gives
\begin{equation}
    F_{\bm r}\simeq\sum_{v=\pm}
    e^{iK_{v}(r_1+r_2)}\chi_v(\bm r),\quad K_{\pm}=\pm \frac{2\pi}{3}
    \label{eq:honey-carriers}
\end{equation}
In this basis the two cones have the same dispersion but different
Hamiltonian matrices. In particular, with $p_\pm=p_1\pm p_2$ as in
Eq.~\eqref{eq:honey-dispersion}, expanding the upper-right element
$h_{AB}=tf^*$ gives
\begin{align}
    h_v&=-v a p_+\rho^x-p_-(b\rho^y+v c\rho^z),
    \\
    (a,b,c)&=\left(\frac{\sqrt3 t}{2},\frac{t}{2},\sqrt3\lambda\right).
    \label{eq:honey-raw-cones}
\end{align}

Define $w=\sqrt{b^2+c^2}$ and
$(\cos\theta,\sin\theta)=(b,c)/w$. Writing $\chi_v=W_v\psi_v$ with
\begin{equation}
    W_+=e^{-i\theta\rho^x/2},\qquad
    W_-=e^{i\theta\rho^x/2}\rho^y ,
\end{equation}
we obtain the same Hamiltonian in both valleys,
\begin{equation}
    W_v^\dagger h_v W_v=-P_X\rho^x-P_Y\rho^y,
    \quad P_X=a p_+,\quad P_Y=w p_- .
    \label{eq:honey-matched-cones}
\end{equation}
Here $X$ is the direction preserved by the mirror and $Y$ is the
direction it reverses. Our Euclidean gamma matrices are
\begin{equation}
    (\gamma^0,\gamma^X,\gamma^Y)=(\rho^z,-\rho^y,\rho^x),
    \quad \bar\psi=\psi^\dagger\rho^z .
    \label{eq:honey-gamma}
\end{equation}
Indeed, $\gamma^0\gamma^X=i\rho^x$ and
$\gamma^0\gamma^Y=i\rho^y$, reproducing
Eq.~\eqref{eq:honey-matched-cones}.
The induced symmetry action of $G_{\mathrm{UV}}$ is displayed in Table~\ref{psg:table-honey}.

\begin{table}[!htbp]
\caption{Honeycomb PSG.  The mirror exchanges $r_1,r_2$ and the two
sublattices; in rescaled coordinates it sends $(X,Y)\to(X,-Y)$.}
\label{psg:table-honey}
\centering\small
\setlength{\tabcolsep}{3pt}
\begin{tabular}{lll}
\toprule
$g$ & lattice image of $F_r$ & Dirac image of $\psi$\\
\midrule
$T_i$ & $F_{r+\bm a_i}$ & $e^{\frac{2\pi i}{3}\nu^z}\psi$\\
$\mathcal R$ & $\rho^x F_{(r_2,r_1)}$ & $\rho^x\nu^z\psi$\\
$\mathcal T$ & $(i\sigma^y) F_r$
 & $\rho^y(i\sigma^y)(i\nu^y)\psi$\\
$\mathcal I$ & $i\rho^y(i\sigma^y)F^\dagger_{-r}$
 & $\rho^y(i\sigma^y)i\nu^z\psi^\dagger$\\
\bottomrule
\end{tabular}
\end{table}

We also remark briefly on a explicit form of the infinitesimal $\epsilon$ that ensures the parent is a genuine $U(1)$ DSL. 
We expect this to be the case, generically, as the $SU(2)$ spin liquid is a fine-tuned point in mean field theory where we only take different sublattice, real hoppings.
Let $c_1=\cos k_1$, $c_2=\cos k_2$, and $c_3=\cos(k_1+k_2)$.
We choose the auxiliary hopping
\begin{equation}
    \delta h_\epsilon=\epsilon g(\bm k)\rho^z,\qquad
    g=(c_1-c_2)(c_2-c_3)(c_3-c_1).
\end{equation}
This choice requires only one shell of real same-sublattice hoppings.
In primitive cell coordinates define
\begin{align}
    \mathcal D_+&=\{(3,1),(2,3),(1,-2)\},\nonumber\\
    \mathcal D_-&=\{(3,2),(1,3),(2,-1)\}.
\end{align}
Expanding the product of cosines gives
\begin{equation}
    4g=\sum_{\bm d\in\mathcal D_+}\cos(\bm k\cdot\bm d)
       -\sum_{\bm d\in\mathcal D_-}\cos(\bm k\cdot\bm d).
\end{equation}
The directed hopping amplitudes on the $A$ sublattice are therefore $+\epsilon/8$
and $-\epsilon/8$ on the two sets, respectively. On $B$ all signs reverse.
This hopping notably preserves all the UV symmetries and leaves the Dirac nodes and frame unaffected.
Furthermore, it will only affect quantities such as the monopole momentum ${k}_{\mathcal{M}}$ perturbatively, leaving our results unaffected.
\subsection{Spin-singlet mass classification}
\label{psg:masses}
All four independent spin-singlet Dirac masses
are $\Gamma_a=\rho^z\nu^a$, $a=0,x,y,z$.  Table~\ref{psg:table-masses} gives
parities of $\psi^\dagger \Gamma_a\psi$, including normal ordering for
charge conjugation. 

\begin{table}[!htbp]
\caption{Mass parities in the common frame.  On honeycomb, $*$ means
that translations mix $\Gamma_x,\Gamma_y$; explicitly
$\psi^\dagger\rho^z\nu^\pm\psi\mapsto
 e^{\mp4\pi i/3}\psi^\dagger\rho^z\nu^\pm\psi$, with
$\nu^\pm=(\nu^x\pm i\nu^y)/2$.}
\label{psg:table-masses}
\centering\small
\setlength{\tabcolsep}{5pt}
\begin{tabular}{crrrr}
\toprule
Honeycomb $a$ & $T_i$ & $\mathcal T$ & $\mathcal R$ & $\mathcal I$\\
\midrule
$0$ & $+$ & $-$ & $-$ & $+$\\
$x$ & $*$ & $+$ & $+$ & $-$\\
$y$ & $*$ & $+$ & $+$ & $+$\\
$z$ & $+$ & $+$ & $-$ & $+$\\
\bottomrule
\end{tabular}
\end{table}

\section{Regulated bands, polarization, and monopole momentum}
\label{app:pol}

\subsection{Lattice monopole momenta from polarization}

Write $z=2\lambda D$ and
$E=\sqrt{t^2|f|^2+z^2}$, defined in Eq.~\eqref{eq:honey-bloch}. To define the occupied-band polarization,
add the QSH regulator $\sigma mg_H\rho^z$ for spin $\sigma=\pm1$, where
\begin{equation}
    g_H\sim{\sin k_1+\sin k_2-\sin(k_1+k_2)}
\end{equation}
Since $\operatorname{sgn}(g_H(\bm K_{\pm}))=\pm 1$, this opens a gap for either spin. The two
occupied spin bands have opposite Chern numbers, and it is their
combined gauge-charge polarization that determines the momentum
of the spin triplet monopole selected by the QSH mass.
Since the Dirac momenta remain fixed as $\lambda$ varies, the relative momenta of the monopoles are independent of $\lambda$, so we expect the change in polarization to be independent of the monopole selection.

From the known spin triplet monopole momenta at $\lambda=0$, we can fix $k_{\mathcal{M}}(0)=0$.
It remains to calculate the change from this reference. With
$\bm d_\sigma=(t\,\mathrm{Re}\,f,t\,\mathrm{Im}\,f,z+\sigma mg_H)$ and
$E_\sigma=|\bm d_\sigma|$, the mixed Berry curvature of the occupied band is
\begin{equation}
    F^{\sigma}_{\lambda i}
    =\frac{\bm d_{\sigma}\cdot
      (\partial_\lambda\bm d_{\sigma}\times\partial_i\bm d_{\sigma})}
      {2E_{\sigma}^3},
    \qquad
    \partial_\lambda P_i
    =\left\langle\sum_{\sigma} F^{\sigma}_{\lambda i}\right\rangle_{\mathrm{BZ}} .
\end{equation}
The advantage
of differentiating with respect to the parameter $\lambda$ is that
$\partial_\lambda\bm d_{\sigma}=(0,0,2D)$. The numerator for $i=1$ becomes
\begin{equation}
    -2t^2D[1+\cos k_1+\cos(k_1+k_2)] ,
\end{equation}
independent of $z$ and its momentum derivatives.
The limit $m\rightarrow0$ can be taken inside the Berry curvature integral. 
At $m=0$ the
denominator is invariant under $k_1\leftrightarrow k_2$. Averaging the numerator with its
mirror image gives $-t^2D^2$. The two spins cancel the factor $1/2$,
and $k_{\mathcal{M}}=-2\pi P_1$ therefore gives
\begin{equation}
    \frac{\partial k_{\mathcal{M}}}{\partial\lambda}
    =2\pi t^2\left\langle\frac{D^2}{E^3}\right\rangle_{\mathrm{BZ}}>0 .
\end{equation}
The square in the numerator is important, as
contributions from different momenta cannot destructively interfere.
The monopole momentum
moves strictly monotonically with $\lambda$.
We can integrate over the nodal singularity without the spin Hall mass: $D=\mathcal{O}(|\bm p|)$ and the cones
remain linear, so the integrand is at worst $\mathcal{O}(1/|\bm p|)$ in two
dimensions. 
We find
\begin{equation}
   k_{\mathcal{M}}(\lambda,0)=2\pi\lambda
    \left\langle\frac{D^2}{|f|^2E}\right\rangle_{\mathrm{BZ}} .
\end{equation}
\section{Numerical monopole momentum from flux insertion}
\label{app:flux}
\begin{figure}[!htbp]
\centering
\includegraphics[width=0.5\textwidth]{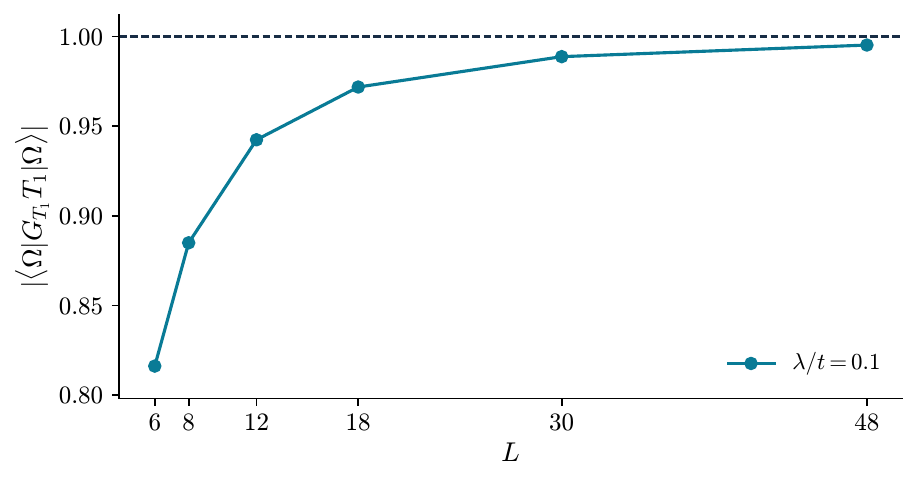}
\caption{Finite size effects in the numerical flux-threading calculations. We see the ground state overlap under translation symmetry approaches $1$ in the large $L$ limit.}
\label{fig:overlap}
\end{figure}
We independently determine the monopole momentum from
the translation overlap of a gauge-neutral Dirac sea in the presence of a flux quantum, following \cite{song_nat_2019}.
We consider the $L\times L$ lattice on the torus
and uniformly spread the monopole flux of $2\pi$.
We can numerically verify the presence of $2$ zero modes per spin and we occupy the zero modes of a single spin species, a choice equivalent to adding the small QSH regulator and selecting the same spin-triplet zero-mode filling.
As mentioned in the main text, all the spin triplet monopoles $\bm{S}$ are convenient probes of the translation symmetry and share the same translation quantum numbers as $V_0$.
We then numerically calculate $k_{\mathcal{M}}=-\operatorname{arg}\langle\Omega|G_{T_1} T_1|\Omega\rangle$, where $G_{T_1}$ is a gauge transformation that keeps the Hamiltonian invariant after applying lattice translation, up to non-contractible Wilson loops.

Our Peierls convention for threading flux is
\begin{equation}
    t_{ij}f_i^\dagger f_j
    \longrightarrow
    t_{ij}e^{ia_{ij}}f_i^\dagger f_j.
\end{equation}
Define $B=2\pi/L^2$ and $\alpha=LB$.
For the three nearest-neighbor hopping coefficients
connecting $A_r$ to $B_r$, $B_{r-\bm e_1}$,
and $B_{r+\bm e_2}$, respectively, we choose
\begin{align}
    a_0(r)&=0, \nonumber\\
    a_1(r)&=\alpha y\delta_{x,0},\\
    a_2(r)&=Bx, \nonumber
\end{align}
respectively. One can check that the oriented sum of coefficient phases around a hexagon is
\begin{equation}
    B-2\pi\delta_{x,L-1}\delta_{y,L-1},
\end{equation}
so every hexagon has the same holonomy $e^{iB}$.

The longer-range hoppings are coupled to the gauge field
by summing the phases along paths of nearest-neighbor links.
For the forward same-sublattice hoppings along
$\bm e_1$, $\bm e_2$, and $\bm e_1+\bm e_2$, we have the Peierls phases $p_i^{(u)}(r)\equiv a_{(r,u),(r+\bm e_i,u)}$ independent of sublattice $u$,
\begin{align}
    p_1(r)&=-a_1(r+\bm e_1),\nonumber\\
    p_2(r)&=a_2(r),\\
    p_{12}(r)&=p_1(r)+p_2(r+\bm e_1).\nonumber
\end{align}
As translation changes the gauge choice for the
uniform flux configuration, we must supplement
the translation with a gauge transformation $G_{T_1}$, given by 
\begin{equation}
    a'_{r,r+d}
    =
    a_{r-\bm e_i,r-\bm e_i+d}
    -\chi_i(r)+\chi_i(r+d).
\end{equation}
With the choice
\begin{equation}
    \chi_1(x,y)=-\alpha y\delta_{x,0},
    \qquad
    \chi_2(x,y)=Bx,
\end{equation}
the gauge configuration transforms under translations as
\begin{align}
    G_{T_1}T_1:\quad (a_0,a_1,a_2)
    &\longmapsto (a_0,a_1,a_2-B),\\
     G_{T_2}T_2:\quad (a_0,a_1,a_2)
    &\longmapsto (a_0,a_1-B,a_2).
\end{align}
Thus, the gauge transformations restore the original
link configuration up to a uniform shift of one set of
link phases.
These are finite size effects that manifest as holonomies
around the noncontractible cycles of the torus, leading to $|\langle\Omega|G_{T_1} T_1|\Omega\rangle|<1$.
The resulting momentum approaches the regulated
polarization result as $L\to\infty$, and has excellent agreement with
the massless polarization formula, as shown in Figure~\ref{fig:overlap}.
\section{Anomaly pullbacks}
\label{app:lsm-anomaly}
\subsection{Brief mathematical background}
For a rank-$n$ real vector bundle $V$, $w_j(V)\in H^j(BH,\mathbb Z_2)$ is its $j$-th Stiefel–Whitney class.
We make use of
the Whitney product formula,
\begin{equation}
    w(V\oplus W)=w(V)w(W),\qquad w(L_z)=1+z.
\end{equation}
We also use the Steenrod square operation, which obeys
\begin{equation}
   Sq^1 z=z^2\quad (\deg z=1),
\quad
Sq^1(ab)=Sq^1(a)b+aSq^1(b)
\end{equation}
and is used in the definition of
the twisted Steenrod square \(\mathfrak{S}\), (see Eq.~\eqref{eq:twisted_sq} and \cite{ye_scipost_2022}).
\subsection{Pullback on honeycomb lattice}
For the purpose of computing characteristic classes, set $k=0$.
The flavor  \(O(6
)_{\mathcal{T}}\) action is given by
\begin{equation}
E\simeq
(\mathcal S\otimes L_{t+r+c})
\oplus  W,
\qquad W=L_{r+c}\oplus\bm1\oplus L_c.
\end{equation}
In terms of \(z=t+r+c\) and \(d=r+c\), 
we see the spin triplet block \(O(3)_{\mathcal{T}}\) has classes
\begin{equation}
\begin{aligned}
w_1(\mathcal S\otimes L_z)&=z,\\
w_2(\mathcal S\otimes L_z)&=s+z^2,\\
w_3(\mathcal S\otimes L_z)&=u+zs+z^3.
\end{aligned}\label{eq:spin_trip_pullback}
\end{equation}
The remaining  \(O(3)_{\mathcal{T}}\) block has
\begin{equation}
    \begin{aligned}
            w_1(W)&=r, \\w_2(W)&=c(r+c),\\ w_3(W)&=0.
    \end{aligned}
\end{equation}
The Whitney formula gives
\begin{equation}
  \begin{aligned}
w_1(E)&=z+r=t+c,\\
w_2(E)&=s+z^2+zr+c(r+c)=s+t^2+tr,\\
w_4(E)&=(s+z^2)c(r+c)+(u+zs+z^3)r.
\end{aligned}  
\end{equation}
Since $w_2(F)=0$ and $w_1(F)=d$,
\begin{equation}
\begin{aligned}
\varphi_{\lambda}^*\Omega_{\mathrm{IR}}
&=(s+z^2)c(r+c)+(u+zs+z^3)r\\
&+(s+t^2+tr)(r+c)^2+(r+c)^4\\
&=ru+rts+rt^3.
\end{aligned}
\end{equation}
A concrete trivializing counterterm from $\mathfrak{S}_{\xi}[a]$ with
\begin{equation}   a=r(s+t^2),\qquad \xi=t+r
\end{equation}
leads to a trivial anomaly \(\mathcal{A}_{UV}\), as desired.
\subsection{Pullback on square lattice}
From the transformations of the monopoles \cite{song_prx_2020,zhang_scipost_2025}, we can find $F=\bm1\oplus L_{q+t}$, where $q=x+y$.
To compute its classes, denote $z=q+t$ and write
\begin{equation}
    E_{}=(\mathcal S\otimes L_z)\oplus W,
\qquad W=L_y\oplus L_z\oplus L_x.
\end{equation}
Using $x^2=y^2=0$, hence $q^2=0$, the spin singlet $O(3)_{\mathcal{T}}$ block has
\begin{equation}
\begin{aligned}
w_1(W)&=t,\\
w_2(W)&=yz+xy+xz=xy+tq,\\
w_3(W)&=xyz=txy.
\end{aligned}
\end{equation}
We can also find for the spin triplet block the identical result as Eq.~\eqref{eq:spin_trip_pullback}.
The Whitney product formula yields
\begin{equation}
\begin{aligned}
w_1(E)&=q,\\
w_2(E)&=s+xy,\\
w_3(E)&=u+qs,\\
w_4(E)&=sxy+t^2s+tu+t^4.
\end{aligned}
\end{equation}
Using $w_1(F)=z$ and $w_2(F)=0$, we find
\begin{equation}
   \begin{aligned}
\varphi_{}^*\Omega_{\mathrm{IR}}
&=sxy+t^2s+tu+t^4+(s+xy)t^2+t^4\\
&=xy(s+t^2)+tu.
\end{aligned} 
\end{equation}
The residual $tu$ term is explicitly trivial because
\begin{equation}
        \mathfrak S^1_{\xi=t}(ts)
=Sq^1(ts)+t^2s
=(t^2s+tu)+t^2s=tu.
\end{equation}

The remaining polynomial is exactly the LSMOH anomaly polynomial, as desired.
\bibliography{refs}
\end{document}